%% file: manuscript.tex
\documentclass[%
 preprint,
 superscriptaddress,
 showkeys,
 amsmath,amssymb,
 aps, physrev, english
floatfix,
]{revtex4-2}

\usepackage{graphicx}
\graphicspath{{figs/}}
\usepackage{dcolumn}
\usepackage{bm}
\usepackage{bbm}

\usepackage[version=3]{mhchem}
\usepackage{acronym} 
\usepackage{longtable}
\usepackage{multirow}
\usepackage[T1]{fontenc}
\acrodef{AHE}[AHE]{anomalous Hall effect}
\acrodef{AHC}[AHC]{anomalous Hall conductivity}
\acrodef{AFM}[AFM]{antiferromagnetic}
\acrodef{ARPES}[ARPES]{angle-resolved photoemission spectroscopy}
\acrodef{BC}[BC]{Berry curvature}
\acrodef{BZ}[BZ]{Brillouin zone}
\acrodef{CBE}[CBE]{conduction band edge}
\acrodef{CD}[CD]{circular dichroism}
\acrodef{DFT}[DFT]{density functional theory}
\acrodef{FM}[FM]{ferromagnetic}
\acrodef{HELO}[HELO]{high-energy local orbital}
\acrodef{HWCC}[HWCC]{hybrid Wannier charge centre}
\acrodef{IPR}[IPR]{inverse participation ratio}
\acrodef{LAPW}[LAPW]{linearized augmented plane wave}
\acrodef{OAM}[OAM]{orbital angular momentum}
\acrodef{PBE}[PBE]{Perdew-Burke-Ernzerhof}
\acrodef{SBC}[SBC]{spin Berry curvature}
\acrodef{SCF}[SCF]{self-consistent field}
\acrodef{SOC}[SOC]{spin-orbit coupling}
\acrodef{TM}[TM]{transition metal}
\acrodef{TMDC}[TMDC]{transition metal dichalcogenide}
\acrodef{TRIM}[TRIM]{time-reversal-invariant momentum}
\acrodef{TRS}[TRS]{time-reversal symmetry}
\acrodef{VBE}[VBE]{valence band edge}

\RequirePackage[normalem]{ulem}
\RequirePackage{color}
\definecolor{RED}{rgb}{1,0,0}
\definecolor{BLUE}{rgb}{0,0,1}
\definecolor{orange}{rgb}{1,0.65,0}
\definecolor{green}{rgb}{0,0.6,0}

\begin{document}


\title{BerryCPT: A perturbation-theory code for the Berry curvature and orbital angular momentum of Bloch states in first-principles calculations}

\author{Andres F. Gomez-Bastidas}
\affiliation{Department of Materials Science and Engineering, McMaster University, 1280 Main Street West, L8S 4L8, Hamilton, Ontario, Canada}

\author{Peter Blaha}
\affiliation{Institute of Materials Chemistry, Vienna University of Technology, Getreidemarkt 9/165-TC, A-1060 Vienna, Austria}

\author{Oleg Rubel}
\email{Contact author: rubelo@mcmaster.ca}
\affiliation{Department of Materials Science and Engineering, McMaster University, 1280 Main Street West, L8S 4L8, Hamilton, Ontario, Canada}

\date{\today}

\begin{abstract}
We present \textsc{BerryCPT}, an open-source post-processing code that computes the band- and $k$-resolved \ac{BC} and \ac{OAM} of Bloch states from \textsc{WIEN2k} and \textsc{VASP} \acl{DFT} calculations. The \textsc{WIEN2k} implementation also allows computing of the spin \ac{BC} and the spin-projected \ac{OAM}.
These quantities are evaluated within degenerate perturbation theory from the interband velocity matrix elements of the Bloch states, directly from the first-principles calculation and without constructing Wannier functions.
As illustrative applications, the band-resolved spin \ac{BC} locates the band inversion in the topological insulator \ce{Bi2Se3}, while the total \ac{BC} of the occupied states plays this role in the noncentrosymmetric topological insulator \ce{Sb2TeSe2}.
The computed \ac{OAM} reproduces the sign pattern of the \acl{CD} measured by \acl{ARPES} for the \ce{WSe2} monolayer and its reversal between the two enantiomers of the chiral semimetal \ce{CoSi}.
The spin-projected \ac{OAM} of the kagome metal \ce{CoSn} follows the momentum dependence of the measured spin-resolved \acl{CD}.
The \ac{OAM} is not a universal proxy for the \ac{BC}, and we quantify how far the two differ, which sets the limits of what the measured dichroism can tell about the \ac{BC}.
Wannier interpolation reproduces the \ac{BC}, and it also recovers the full \ac{OAM} provided that the interface to the first-principles code directly computes the required matrix elements of the Hamiltonian between Bloch states at neighbouring $k$ points.
\end{abstract}

\maketitle
\acresetall 


\section{Introduction}

The geometry of Bloch states in crystalline solids determines a range of measurable responses \cite{Xiao_RMP_82_2010, Vanderbilt_Berry_2018}.
The Berry phase underlies the modern theory of electric polarization \cite{King-Smith_PRB_47_1993, Resta_EL_22_1993} and the classification of topological insulators and semimetals \cite{Hasan_RMP_82_2010, Qi_RMP_83_2011, Ando_JPSJ_82_2013, Armitage_RMP_90_2018}. Beyond these roles, the geometric properties of Bloch states also enter directly into electronic response functions. For instance, the intrinsic \ac{AHC} is the integral of the \ac{BC} of the occupied states over the \ac{BZ}, while the intrinsic spin Hall conductivity is the corresponding integral of the \ac{SBC} \cite{Xiao_RMP_82_2010, Sinova_RMP_87_2015}.
Similarly, the orbital magnetization is built from the \ac{OAM} of Bloch electrons together with a \ac{BC} term \cite{Thonhauser_PRL_95_2005, Xiao_RMP_82_2010}, and the \ac{OAM} is also what \ac{CD} in \ac{ARPES} is sensitive to \cite{Park_PRB_85_2012, Park_PRL_108_2012}.
Experiments access these quantities through integrals over the \ac{BZ} or through photoemission matrix elements, whereas their interpretation requires the underlying $k$- and band-resolved \ac{BC}, \ac{SBC} and \ac{OAM}, which are the quantities computed in this work.

Among these quantities, the \ac{BC} is the primary local one.
Unlike the Berry connection from which it is derived, the \ac{BC} is gauge invariant and uniquely defined at each $k$ point of the \ac{BZ} \cite{Xiao_RMP_82_2010, Vanderbilt_Berry_2018}.
By Stokes' theorem, the Berry phase accumulated along a closed loop in $k$ space is the flux of the \ac{BC} through a surface bounded by the loop \cite{Berry_PRSLSA_392_1984, Xiao_RMP_82_2010}, and the integral of the \ac{BC} over a closed two-dimensional slice of the \ac{BZ} gives the Chern number \cite{Thouless_PRL_49_1982, Kohmoto_AP_160_1985}.
For loops that wind across the \ac{BZ}, such as those defining the Zak phase behind the polarization \cite{Zak_PRL_62_1989} and the \acp{HWCC} used to obtain $\mathbb{Z}_2$ invariants \cite{GomezBastidas_CPC_292_2023}, the \ac{BC} fixes only the change of the Berry phase from one loop to the next, so these invariants require the Berry phases themselves \cite{Vanderbilt_Berry_2018}.
The \ac{BC} also acts as an effective magnetic field in momentum space, since an electric field gives the carriers an anomalous velocity transverse to the field and proportional to the \ac{BC} \cite{Chang_PRB_53_1996, Xiao_RMP_82_2010}.
This anomalous velocity is the origin of the intrinsic \acl{AHE} \cite{Xiao_RMP_82_2010}, and first-principles calculations of the \ac{AHC} rest on an accurate description of the \ac{BC} \cite{Yao_PRL_92_2004, Gradhand_JPCM_24_2012}.

The \ac{BC} is thus observed through its integrated effects, such as the \acl{AHE} and the valley Hall effect \cite{Xiao_RMP_82_2010, Mak_NP_10_2016}, whereas its distribution in momentum space is not directly accessible to experiment.
The closest probe at present is the \ac{CD} in \ac{ARPES}, which is sensitive to the \ac{OAM} of the initial states along the propagation direction of the light \cite{Park_PRB_85_2012, Kim_PRB_85_2012, Park_PRL_108_2012}.
In a two-band model in which the parent atomic orbitals carry no orbital moment, the \ac{OAM} of a band is proportional to its \ac{BC} \cite{Xiao_PRL_99_2007, Yao_PRB_77_2008}, and on this basis the \ac{CD} has been used as a proxy for the \ac{BC} \cite{Chang_JPCM_20_2008, Cho_PRL_121_2018, Schueler_SA_6_2020, Uenzelmann_NC_12_2021}, most recently to reconstruct the quantum geometric tensor, whose imaginary part is the \ac{BC}, of the kagome metal CoSn \cite{Kang_NP_21_2024}.
Outside this limit, when several bands or atomic orbitals with an orbital moment contribute \cite{Pezo_PRB_106_2022}, the \ac{OAM} and the \ac{BC} are no longer proportional, and the measured \ac{CD} is further shaped by interfering final-state channels \cite{Erhardt_PRL_132_2024} and by the experimental geometry.
Calculations that provide the $k$- and band-resolved \ac{OAM} alongside the \ac{BC} are therefore needed to interpret these measurements.

In nonmagnetic centrosymmetric crystals, such as \ce{Bi2Se3}, the combination of time-reversal and inversion symmetry makes the \ac{BC} and the \ac{OAM} summed over each Kramers pair vanish at every $k$ point \cite{Xiao_RMP_82_2010, Vanderbilt_Berry_2018}.
The geometry of such bands is then hidden in their spin-resolved counterparts \cite{Cho_PRL_121_2018, Kang_NP_21_2024}.
The \ac{SBC} is not subject to this constraint and governs the intrinsic spin Hall conductivity \cite{Gradhand_JPCM_24_2012, Sinova_RMP_87_2015}, which has been computed from it for many materials \cite{Guo_PRL_94_2005, Yao_PRL_95_2005, Qiao_PRB_98_2018, Ryoo_PRB_99_2019, Bhowal_PRB_102_2020, Miura_PRM_5_2021, Suneetha_ATS_7_2024, Guo_PRL_100_2008, Zhou_PRB_99_2019, Qu_PRB_107_2023, Shen_PRB_108_2023, Jain_JAP_135_2024, Yu_PRB_104_2021, Sachdeva_PRB_107_2023, Farzaneh_PRM_4_2020}.
Because the spin Hall conductivity is an integral over the whole \ac{BZ}, its magnitude cannot be inferred from the \ac{SBC} texture alone, but the texture serves as a $k$-resolved marker of the geometry of the Bloch states, as in recent studies of kagome metals \cite{DiSante_NP_19_2023, Li_NP_20_2024}.
Likewise, the spin-projected \ac{OAM} remains finite in centrosymmetric crystals and has been probed by spin-resolved \ac{CD}-\ac{ARPES} in CoSn \cite{Kang_NP_21_2024}.
Band inversion driven by \ac{SOC}, the hallmark of the topological phase transition in topological insulators \cite{Bernevig_S_314_2006, Zhang_NP_5_2009, Xiao_RMP_82_2010, Vanderbilt_Berry_2018, Ando_JPSJ_82_2013, Zhang_PSSR_7_2012}, is tied to the \ac{BC} and \ac{OAM} of the bands involved \cite{Erhardt_PRL_132_2024}.
In this work, we use the band-resolved \ac{SBC} to locate the \ac{SOC}-induced band inversion in the \ac{BZ} of a centrosymmetric topological insulator, and the total \ac{BC} of the occupied states in a noncentrosymmetric one, where it no longer vanishes.

\Ac{DFT} is the standard framework for computing the \ac{BC}, \ac{SBC} and \ac{OAM} \cite{Martin_2020_ElectrStruct}, and several routes from the \ac{DFT} Bloch states to the \ac{BC} are in use.
Most open-source implementations rely on Wannier interpolation \cite{Wang_PRB_74_2006, Pizzi_JPCM_32_2020}, as in \textsc{WannierBerri} \cite{Tsirkin_nCM_7_2021} and \textsc{WannierTools} \cite{Wu_CPC_224_2018}, which gives the \ac{BC} efficiently on dense $k$ grids once maximally localized Wannier functions have been constructed.
The \ac{BC} can also be obtained from Berry phases around small loops of a discretized \ac{BZ} \cite{Fukui_JPSJ_74_2005}, as implemented in our \textsc{BerryPI} code for \textsc{WIEN2k} \cite{Ahmed_CPC_184_2013, GomezBastidas_CPC_292_2023} and in \textsc{VASPBERRY} for \textsc{VASP} \cite{Kim_zenodo_VASPBERRY_2018}.
A third route evaluates the \ac{BC} directly as a Kubo-like sum over states with the velocity matrix elements of the Bloch states, as first done for the \ac{AHC} of bcc Fe with the \ac{LAPW} method \cite{Yao_PRL_92_2004} and for the intrinsic spin Hall conductivity of semiconductors \cite{Guo_PRL_94_2005, Yao_PRL_95_2005}.
For \textsc{WIEN2k}, this route has recently been implemented in \textsc{PY-BerryAHC} \cite{Pandey_arXiv_2504.00123_2025} and its \textsc{C++} successors \textsc{C-BerryANC} and \textsc{C-BerryTrans} \cite{Pandey_arXiv_2505.19280_2025, Pandey_CPC_327_2026}, which read the eigenvalues and momentum matrix elements written by the \texttt{OPTIC} module and store the band-resolved \ac{BC} to evaluate the anomalous Hall and Nernst conductivities over ranges of temperature and chemical potential.
None of these codes computes the \ac{SBC} or the \ac{OAM}.
\textsc{VASPBERRY} also provides a Kubo-like evaluation of the \ac{BC} from \textsc{VASP} matrix elements, but not of the \ac{OAM} \cite{Kim_zenodo_VASPBERRY_2018}.

All sum-over-states methods share one cost, namely the empty states needed to converge the band sum.
Density functional perturbation theory avoids this cost by obtaining the first-order change of the wave functions with $\bm{k}$ from a Sternheimer equation instead.
\textsc{ABINIT} \cite{Gonze_CPC_248_2020} follows this route for effective masses \cite{LaflammeJanssen_PRB_93_2016} and for the orbital magnetization of insulators \cite{Zwanziger_PRB_107_2023}, and the open-source plane-wave code \textsc{CPW2000} extends it to a unified treatment of the band-resolved \ac{BC}, quantum metric, orbital magnetic moment and effective masses, including degenerate bands \cite{Martins_SP_19_2025}.
The trade-off, however, is that the Sternheimer route requires the action of the Hamiltonian and of its derivative with respect to $\bm{k}$, including the nonlocal and overlap terms, on trial wave functions, which is available only inside the \ac{DFT} code.
\textsc{VASP} solves such an equation internally for the static dielectric response \cite{Gajdos_PRB_73_2006}, but a post-processing code such as \textsc{BerryCPT} has access only to the eigenvalues and matrix elements written out by \textsc{WIEN2k} and \textsc{VASP}, from which the Sternheimer equation cannot be set up.

In this context, we introduce \textsc{BerryCPT} \cite{Rubel_git_berrycpt}, a \textsc{Fortran} post-processing code that follows the sum-over-states route for both \textsc{WIEN2k} \cite{Blaha_JCP_152_2020} and \textsc{VASP} \cite{Kresse_PRB_47_1993, Kresse_CMS_6_1996}.
It computes the band- and $k$-resolved \ac{BC} and \ac{OAM} from Kubo-like perturbation sums \cite{Kubo_JPSJ_12_1957, Wang_PRB_74_2006}, and for \textsc{WIEN2k} it adds the \ac{SBC} and the spin-projected \ac{OAM}.
Within each group of degenerate bands, \textsc{BerryCPT} applies the degenerate perturbation theory from our effective-mass code \textsc{mstar} \cite{Rubel_CPC_261_2021}, which keeps the band-resolved values finite at accidental and symmetry-enforced degeneracies, whereas the other sum-over-states codes for the \ac{BC} exclude pairs of degenerate bands from the band sum \cite{Pandey_CPC_327_2026} or restrict band-resolved output to nondegenerate bands \cite{Kim_zenodo_VASPBERRY_2018}.
This matters in nonmagnetic centrosymmetric crystals, where every band belongs to a Kramers pair and the nondegenerate expression diverges within each pair.
\textsc{BerryCPT} requires no Wannier functions, and since the perturbation sums contain no derivatives of the wave functions with respect to $\bm{k}$, the results are free from the branch ambiguity of the Berry-phase approach used in \textsc{BerryPI} \cite{GomezBastidas_CPC_292_2023}.
The band sums converge quickly for the \ac{BC} but slowly for the \ac{OAM}, and in \textsc{WIEN2k} the \acp{HELO} \cite{Laskowski_PRB_85_2012} improve the description of high-energy states inside the atomic spheres and make full convergence of the band sums possible.
The band-resolved \ac{OAM} is also available without Wannier functions from \textsc{CPW2000} \cite{Martins_SP_19_2025}, and it can be extracted from the Land\'e $g$ factors that \textsc{VASP2KP} computes for selected bands at a given $k$ point, once the spin contribution is subtracted \cite{Zhang_CPL_40_2023}.
\textsc{BerryCPT} provides the \ac{OAM} as a post-processing step for \textsc{WIEN2k} and \textsc{VASP}, band by band along arbitrary $k$ paths.
To the best of our knowledge, no other open-source code computes the band-resolved \ac{SBC} and the spin-projected \ac{OAM} directly from the \ac{DFT} matrix elements, without an intermediate Wannier or tight-binding step.
\textsc{BerryCPT} and the \textsc{WIEN2k} codes of \citet{Pandey_arXiv_2504.00123_2025} are thus complementary, as theirs target transport coefficients on dense $k$ meshes, whereas ours targets the band- and spin-resolved quantities that connect the band structure to spectroscopy and to band inversion.

In the theoretical background, we present the perturbation theory formulation together with the mathematical conventions used throughout, its implementation and the computational details.
In the results, we first compute the \ac{BC} and \ac{SBC} of the \ce{MoS2} monolayer, which serves as a benchmark. The \ac{BC} is checked for convergence with the number of bands against a reference with \acp{HELO} and compared with plane-wave \textsc{VASP} and Wannier-based results.
We then use the band-resolved \ac{SBC} to locate the band inversion in the strong topological insulator \ce{Bi2Se3} ($R\bar{3}m$) by comparing the physical \ac{SOC} with a reduced \ac{SOC} that makes the material trivial, and we use the trivial $Pnma$ polymorph of \ce{Bi2Se3}, which has the same atomic \ac{SOC}, as a control.
For the noncentrosymmetric topological insulator \ce{Sb2TeSe2} ($R3m$), the total \ac{BC} of the occupied states serves as the marker of the band inversion instead, and the topology is confirmed by the flow of the \acp{HWCC}.
The \ac{OAM} is validated first for \ce{MoS2} against the same reference, where we examine its slower convergence with the number of bands and compare with plane-wave \textsc{VASP} and with Wannier interpolation in \textsc{WannierBerri}.
It is then compared with \ac{CD}-\ac{ARPES} data for the \ce{WSe2} monolayer, for the two enantiomers of the chiral topological semimetal \ce{CoSi}, and, through the spin-projected \ac{OAM}, for the kagome metal \ce{CoSn}.

\section{Theoretical background and implementation}\label{sec: Theoretical}

\subsection{Perturbation theory formulation}

\subsubsection{Berry curvature}

A band- and $k$-resolved \ac{BC} vector field is defined as \cite{Berry_PRSLSA_392_1984, Zak_PRL_62_1989}
\begin{equation}\label{eq:Omega(n,k) general definition}
    \bm{\Omega}_{n}(\bm{k}) = 
        \mathbbm{i}\, \nabla_{\bm{k}} \times \langle u_{n,\bm{k}} | \nabla_{\bm{k}} u_{n,\bm{k}}\rangle
        .
\end{equation}
It becomes a central quantity to characterize topology of Bloch states $\psi_{n,\bm{k}}(\bm{r})=u_{n,\bm{k}}(\bm{r})e^{\mathbbm{i}\bm{k}\cdot\bm{r}}$ \cite{Thouless_PRL_49_1982, Kohmoto_AP_160_1985}.
Here $u_{n,\bm{k}}(\bm{r})$ is a cell-periodic part of the Bloch function, $n$ is the band index, and $\bm{k}$ is the electron wave vector.
A gauge freedom and discrete sampling make the derivative $\nabla_{\bm{k}} u_{n,\bm{k}}$ inaccessible in a straightforward way in standard plane-wave or \ac{LAPW} \ac{DFT} outputs.
To circumvent this, it is possible to discretize reciprocal space into multiple loops of $k$ points and infer the \ac{BC} from the Berry phase accumulated along each loop \cite{Fukui_JPSJ_74_2005, Asboth-Berry_phase-2016, Paz_AQT_3_2019, GomezBastidas_CPC_292_2023}.
However, the Berry phase is defined only modulo $2\pi$, so the curvature extracted in this way inherits a branch ambiguity that must be resolved by enforcing continuity.

Alternatively, \citet{Kohmoto_AP_160_1985} elaborated on the influential paper by \citet{Thouless_PRL_49_1982} by drawing a parallel between the Kubo formula for Hall conductivity \cite{Aoki_SSC_38_1981} and its expression in terms of the curl of the Berry vector potential $\mathbbm{i}\langle u_{n,\bm{k}} | \nabla_{\bm{k}} u_{n,\bm{k}}\rangle$ \cite{Berry_PRSLSA_392_1984}, which leads to the \ac{BC} tensor written as a sum over all bands (occupied and unoccupied) \cite{Chang_PRB_53_1996}
%
\begin{equation}\label{eq:Omega(n,k,alpha,beta)-PT}
    \Omega_{\alpha\beta,n}(\bm{k}) = 
    -2 \hbar^2 \operatorname{Im}
    \sum_{n' \neq n}
        \frac
        {
            \langle u_{n,\bm{k}} | \hat{v}_{\alpha} | u_{n',\bm{k}}\rangle
            \langle u_{n',\bm{k}} | \hat{v}_{\beta} | u_{n,\bm{k}}\rangle
        }
        {( E_{n,\bm{k}} - E_{n',\bm{k}} )^2},
\end{equation}
which is also present in the original paper by \citet{Berry_PRSLSA_392_1984}.
Here $\alpha,\beta \in \{x, y, z\}$ are Cartesian components, $\hat{\bm{v}}$ is the velocity operator, $E_{n,\bm{k}}$ is the band energy.
Throughout this work, wave vectors include the factor $2\pi$, so that $\Omega$ has the dimension of length squared and its integral over a closed two-dimensional \ac{BZ} equals $2\pi$ times the Chern number \cite{Xiao_RMP_82_2010}.
There are only three independent components of the $\Omega_{\alpha\beta,n}(\bm{k})$ tensor, which are converted to the pseudovector
\begin{equation}\label{eq:Omega(n,k) vector conversion}
    \bm{\Omega}_{n}(\bm{k}) = 
    \{ 
        \Omega_{yz,n}(\bm{k}),
        \Omega_{zx,n}(\bm{k}),
        \Omega_{xy,n}(\bm{k})
    \}
\end{equation}
using the Levi-Civita permutation symbol or by analogy with the numerator in Eq.~\eqref{eq:Omega(n,k,alpha,beta)-PT} with the vector product.
Because Eq.~\eqref{eq:Omega(n,k,alpha,beta)-PT} contains no derivatives of the wave functions with respect to $\bm{k}$, its value does not depend on the phases of the eigenstates at different $\bm{k}$ points \cite{Xiao_RMP_82_2010}.
The drawback of Eq.~\eqref{eq:Omega(n,k,alpha,beta)-PT} is that more empty states than in a regular total energy calculation are needed to converge the perturbation sum \cite{Rubel_CPC_261_2021}.
However, we expect the sum over bands to converge faster than effective masses \cite{Rubel_CPC_261_2021} due to the square vs linear energy difference in denominator.
Equation~\eqref{eq:Omega(n,k,alpha,beta)-PT} has been successfully employed in the past \cite{Yao_PRL_92_2004, Stejskal_SR_12_2022} to compute the \ac{BC} and \ac{AHC} using velocity (or momentum) matrix elements obtained from first-principles \ac{DFT} packages as an input.
It should also be noted that Eq.~\eqref{eq:Omega(n,k,alpha,beta)-PT} is limited to nondegenerate bands, and its generalization to degenerate perturbation theory will be discussed later in this section.

The total \ac{BC} is obtained by summing up the individual contributions of all occupied bands
\begin{equation}\label{eq:Omega(k) total general}
    \bm{\Omega}(\bm{k}) = 
        \sum_n^{\text{occ.}}
        \bm{\Omega}_{n}(\bm{k})
        .
\end{equation}
When we add all terms for all occupied bands in Eq.~\eqref{eq:Omega(k) total general}, the cross-terms in the perturbation sum that belong to the states in the valence band ($n' \in \text{occ.}$) will cancel out.
More explicitly, for every pair of occupied bands $(n,n')$ the contribution to $\Omega_{\alpha\beta}(\bm{k})$ with $(n,n')$ is equal in magnitude and opposite in sign to the term with $(n',n)$, because swapping $n \leftrightarrow n'$ turns the numerator in Eq.~\eqref{eq:Omega(n,k,alpha,beta)-PT} into its complex conjugate.
Thus the final expression for the total \ac{BC} involves the perturbation sum between occupied and unoccupied states only \cite{Wang_PRB_74_2006}
\begin{equation}\label{eq:Omega(k,alpha,beta) total PT}
    \Omega_{\alpha\beta}(\bm{k}) = 
    -2 \hbar^2 \operatorname{Im}
    \sum_{n}^{\text{occ.}}
    \sum_{n'}^{\text{unocc.}}
    \frac
    {
        v_{\alpha,nn',\bm{k}} v_{\beta,n'n,\bm{k}}
    }
    {( E_{n,\bm{k}} - E_{n',\bm{k}} )^2}
    ,
\end{equation}
where $v_{\alpha,nn',\bm{k}} = \langle u_{n,\bm{k}}|\hat v_\alpha|u_{n',\bm{k}}\rangle$. In this form, the denominator involves only energy differences between occupied and unoccupied bands.
Any possible degeneracies within the occupied (or unoccupied) manifold do not lead to divergence, and there is no need to employ degenerate perturbation theory when evaluating the total \ac{BC}.

The Kubo-like expression for the $k$- and band-resolved quantity that we refer to as the $\sigma_z$ \ac{SBC} was already implicit in early intrinsic spin Hall theory \cite{Murakami_PRB_69_2004, Guo_PRL_94_2005, Shi_PRL_96_2006}, where spin transport coefficients were expressed as \ac{BZ} integrals of a Kubo integrand built from spin-current and velocity operators.
The explicit \textit{ab initio} formulation for the \ac{SBC} was given around the same time in first-principles calculations of the intrinsic spin Hall conductivity \cite{Yao_PRL_95_2005}
\begin{equation}\label{eq:Omega(s_z,n,k,alpha,beta)-PT}
    \Omega_{\alpha\beta,n}^{(\sigma_z)} (\bm{k}) =
        -2 \hbar^2 \operatorname{Im} \sum_{n' \neq n}
        \frac{
            J_{\alpha,nn',\bm{k}}^{(\sigma_z)}\,
            v_{\beta,n'n,\bm{k}}
        }{
            ( E_{n,\bm{k}} - E_{n',\bm{k}} )^2
        }
        ,
\end{equation}
where $J_{\alpha,nn',\bm{k}}^{(\sigma_z)} = \langle u_{n,\bm{k}}| \hat{J}_{\alpha}^{(\sigma_z)} | u_{n',\bm{k}}\rangle$ is the $\sigma_z$-normalized spin current matrix element of the operator $\hat{J}_{\alpha}^{(\sigma_z)} = \tfrac{1}{2} \{ \hat{v}_{\alpha}, \hat{\sigma}_{z} \}$, with $\hat{\sigma}_{z} = \left(\begin{smallmatrix}1 & 0 \\ 0 & -1\end{smallmatrix}\right)$ being the Pauli matrix.
The corresponding physical spin current operator, associated with $ \hat{s}_z = \tfrac{\hbar}{2}\hat{\sigma}_z$, is then $\hat{J}_{\alpha}^{(s_z)} = \tfrac{1}{2} \{ \hat{v}_{\alpha}, \hat{s}_{z} \} = \tfrac{\hbar}{2} \hat{J}_{\alpha}^{(\sigma_z)}$.
With the $\sigma_z$-normalized spin current operator $\hat{J}_{\alpha}^{(\sigma_z)}$ acting on spinor wave functions
\begin{equation}
    |u_{n,\bm{k}}\rangle =
    \begin{pmatrix}
        |u_{n,\bm{k}}^{\uparrow}\rangle\\
        |u_{n,\bm{k}}^{\downarrow}\rangle
    \end{pmatrix}
    ,
\end{equation}
we obtain its matrix element
\begin{equation}
        J_{\alpha,nn',\bm{k}}^{(\sigma_z)} 
    =
    v_{\alpha,nn',\bm{k}}^{\uparrow\uparrow}
    - v_{\alpha,nn',\bm{k}}^{\downarrow\downarrow}
\end{equation}
expressed in terms of spin-diagonal velocity matrix elements $v_{\alpha,nn',\bm{k}}^{\uparrow\uparrow} = \langle u_{n,\bm{k}}^{\uparrow} | \hat{v}_{\alpha} | u_{n',\bm{k}}^{\uparrow}\rangle$ and $v_{\alpha,nn',\bm{k}}^{\downarrow\downarrow} =  \langle u_{n,\bm{k}}^{\downarrow} | \hat{v}_{\alpha} | u_{n',\bm{k}}^{\downarrow}\rangle$.
The \ac{SBC} depends on the choice of the spin quantization axis, since it is the $\sigma_z$ component of a spin current that is linear in the spin direction, and for degenerate bands only the sum over each degenerate group is linear in that direction.
The total \ac{SBC} $\bm{\Omega}^{(\sigma_z)} (\bm{k})$ can be written similar to Eq.~\eqref{eq:Omega(k) total general}.

\subsubsection{Orbital angular momentum of Bloch states}

The \ac{OAM} of Bloch electrons is associated with the operator $\hat{\bm{L}} = \hat{\bm{r}} \times \hat{\bm{p}}$, where $\hat{\bm{r}}$ and $\hat{\bm{p}}$ denote the position and momentum operators, respectively.
In tensor form it can be written as \cite{Chang_PRB_53_1996} 
\begin{equation}
    L_{\alpha \beta,n}(\bm{k})
    =
    -\,\frac{2m_0}{\hbar} \operatorname{Im}
    \left\langle
        \partial_{k_{\alpha}} u_{n,\bm{k}}
        \right|
            [\hat{H}(\bm{k})-E_{n,\bm{k}}]
        \left|
        \partial_{k_{\beta}} u_{n,\bm{k}}
    \right\rangle
    .
\end{equation}
Here, $\hat{H}(\bm{k})$ represents a $k$-dependent Hamiltonian operator and $m_0$ is the electron mass.
After replacing the derivatives in reciprocal space by a Kubo-like summation over bands, the band- and $k$-resolved \ac{OAM} tensor takes the form \cite{Chang_PRB_53_1996} 
\begin{equation}\label{eq:L(alpha,beta,n,k) PT}
    L_{\alpha \beta,n}(\bm{k})
    =
    2m_0 \hbar \operatorname{Im}
    \sum_{n' \neq n}
        \frac
        {
            v_{\alpha,nn',\bm{k}} v_{\beta,n'n,\bm{k}}
        }{
            E_{n,\bm{k}} - E_{n',\bm{k}}
        }
    .
\end{equation}
The \ac{OAM} is associated with the orbital magnetic moment of Bloch electrons and contributes to the magnetization of materials in a manner analogous to the spin magnetic moment \cite{BurgosAtencia_APX_9_2024, Shi_PRL_99_2007}, serving as a fundamental component of the modern theory of orbital magnetization  \cite{Thonhauser_PRL_95_2005, Shi_PRL_99_2007}.
Equation~\eqref{eq:L(alpha,beta,n,k) PT} is the self-rotation angular momentum of the wave packet in the Bloch formulation of the modern theory.
In the equivalent Wannier formulation it comprises both the intra-atomic contribution inherited from the parent atomic orbitals and the inter-atomic itinerant contribution \cite{Pezo_PRB_106_2022, BurgosAtencia_APX_9_2024}.

Furthermore, in the subsequent sections, we will analyze the expectation value of the \ac{OAM} operator, projected onto the spin-up subspace \cite{Mazzola_N_626_2024}
\begin{equation}\label{eq:L(s_z up,n,k,alpha,beta)-PT}
    \bm{L}_{n}^{(\sigma_z\uparrow)}(\bm{k}) =
    \langle 
        u_{n,\bm{k}} |
            \hat{P}_{\sigma_z\uparrow}
            \hat{\bm{L}}
            \hat{P}_{\sigma_z\uparrow} 
        | u_{n,\bm{k}} 
    \rangle,
\end{equation}
where $\hat{P}_{\sigma_z\uparrow} = \frac{1}{2}(I_2 + \hat{\sigma}_z) = \left(\begin{smallmatrix}1 & 0 \\ 0 & 0\end{smallmatrix}\right)$ represents the projection operator onto spin-up states with $I_2$ being the $2 \times 2$ identity matrix. The spin-down projection $L^{(\sigma_z\downarrow)}$ is defined likewise with $\hat{P}_{\sigma_z\downarrow} = \frac{1}{2}(I_2 - \hat{\sigma}_z)$.
Equation~\eqref{eq:L(s_z up,n,k,alpha,beta)-PT} is evaluated from the spin-diagonal velocity matrix elements as follows
\begin{equation}\label{eq:L(s_z up,alpha,beta,n,k) PT}
    L_{\alpha \beta,n}^{(\sigma_z\uparrow)}(\bm{k})
    \approx
    2m_0 \hbar \operatorname{Im}
    \sum_{n' \neq n}
        \frac
        {
            v_{\alpha,nn',\bm{k}}^{\uparrow \uparrow}
            v_{\beta,n'n,\bm{k}}^{\uparrow \uparrow}
        }{
            E_{n,\bm{k}} - E_{n',\bm{k}}
        }
    .
\end{equation}
The approximation sign reflects that, for spinors that are not spin-pure, the values from Eq.~\eqref{eq:L(s_z up,alpha,beta,n,k) PT} do not satisfy $L^{(\sigma_z\uparrow)} + L^{(\sigma_z\downarrow)} = L$, which holds for Eq.~\eqref{eq:L(s_z up,n,k,alpha,beta)-PT}.
The deficiency comes from the products $v^{\uparrow\uparrow}_{\alpha,nn'}v^{\downarrow\downarrow}_{\beta,n'n}$ and $v^{\downarrow\downarrow}_{\alpha,nn'}v^{\uparrow\uparrow}_{\beta,n'n}$, which enter $L_{\alpha\beta,n}$ in Eq.~\eqref{eq:L(alpha,beta,n,k) PT} through $v_{\alpha,nn'}=v^{\uparrow\uparrow}_{\alpha,nn'}+v^{\downarrow\downarrow}_{\alpha,nn'}+{}$spin-flip terms, but are absent from both spin-projected sums.
In the following sections, we verify our \ac{OAM} implementation by comparing our computational simulations with literature reports of \ac{CD}-\ac{ARPES}, which are qualitatively consistent with \ac{OAM} signatures.

\subsubsection{Numerical stabilization and code-specific implementation details}

Code-specific notes: \textsc{WIEN2k} outputs momentum matrix elements $\bm{p}_{nn',\bm{k}}$, as well as their spin-diagonal counterparts, which are converted to velocity matrix elements as $\bm{v}_{nn',\bm{k}} = \bm{p}_{nn',\bm{k}}/m_0$.
This conversion holds only for a local potential, since a nonlocal potential $\hat{V}_\text{NL}$ adds the term $(\mathbbm{i}/\hbar)[\hat{V}_\text{NL},\hat{\bm{r}}]$ to the velocity operator, which is not implemented in \textsc{WIEN2k} \cite{Rubel_CPC_261_2021}.
\textsc{WIEN2k} calculations with \textsc{BerryCPT} are therefore restricted to semilocal exchange-correlation functionals and exclude hybrid functionals.
With \ac{SOC}, the momentum matrix elements are evaluated between the spinor Bloch states, so the \ac{SOC} enters through the wave functions.
The momentum operator is spin independent, so its spin-flip blocks ($\uparrow\downarrow$ and $\downarrow\uparrow$) vanish, and its matrix elements are sums of the spin-diagonal blocks ($\uparrow\uparrow$ and $\downarrow\downarrow$).
Only the spin-orbit correction to the velocity operator itself, $(\hbar/4m_0^2c_0^2)\,\hat{\bm{\sigma}}\times\nabla V$, with the vector of Pauli matrices $\hat{\bm{\sigma}}$, the crystal potential $V$ and the speed of light $c_0$, which would add spin-flip blocks through $\hat{\sigma}_x$ and $\hat{\sigma}_y$ and a spin-diagonal term through $\hat{\sigma}_z$, is not included.
Its effect on low-energy states is negligible \cite{Kim_PRB_98_2018}.
For a local potential, $\nabla V = -(\mathbbm{i}/\hbar)[\hat{H},\hat{\bm{p}}]$ apart from relativistic terms in $\hat{H}$.
The correction to the velocity matrix element between two Bloch states is then $\langle\psi_{n,\bm{k}}|\hat{\bm{p}}\times\hat{\bm{\sigma}}|\psi_{n',\bm{k}}\rangle/m_0$ multiplied by the dimensionless factor $\mathbbm{i}(E_{n,\bm{k}}-E_{n',\bm{k}})/(4m_0c_0^2)$ \cite{Bouldi_EPJB_90_2017}.
The magnitude of this factor is only of the order of $10^{-3}$ even for energy differences of nearly 3~keV, which are reached with \acp{HELO}.
This correction is also the only source of spin-flip terms in the velocity matrix elements, so these terms are negligible as well.

\textsc{VASP} computes derivative overlaps $\langle u_{n,\bm{k}}|\nabla_{\bm{k}} u_{n',\bm{k}}\rangle$ from the longitudinal expression, which includes the nonlocal projector augmented-wave terms \cite{Gajdos_PRB_73_2006}, so the matrix elements obtained from them are velocity matrix elements.
The dipole matrix elements $\bm r_{nn',\bm{k}}=\mathbbm{i}\langle u_{n,\bm{k}}|\nabla_{\bm{k}} u_{n',\bm{k}}\rangle$, which \textsc{VASP} writes to the \texttt{WAVEDER} file as $\langle u_{n,\bm{k}}|-\mathbbm{i}\nabla_{\bm{k}} u_{n',\bm{k}}\rangle = -\bm r_{nn',\bm{k}}$, are converted into velocity matrix elements using
\begin{equation}\label{eq:r -> p}
    \bm{v}_{nn',\bm{k}}
    = 
    \frac{\mathbbm{i}}{\hbar}
    \left(
        E_{n,\bm{k}} - E_{n',\bm{k}}
    \right)
    \bm{r}_{nn',\bm{k}}
    .
    \quad
    \quad
    (n \neq n')
\end{equation}
At present, \textsc{VASP} does not output spin-diagonal matrix elements, which limits its use to non-spin-resolved quantities.

The handling of degenerate or nearly degenerate states is implemented using a degenerate perturbation theory same as in Ref.~\citenum{Rubel_CPC_261_2021}.
A set of bands at a given $\bm{k}$ point is treated as degenerate when the energy spread between sequential elements of the set does not exceed a fixed tolerance, $|E_{n,\bm{k}} - E_{n',\bm{k}}| \leq 10^{-5}$~Ha.
Within each such subspace, we follow second-order degenerate perturbation theory.
The couplings between the degenerate states and all states outside the subspace are first summed into an effective Hermitian matrix defined within the subspace, which is the non-Abelian \ac{BC} or \ac{OAM} matrix \cite{Xiao_RMP_82_2010}.
This matrix is then diagonalized, and its eigenvalues are assigned to the bands of the degenerate group, which is equivalent to working in the ``good'' zeroth-order basis of the subspace.
This prevents numerical instabilities and avoids unphysical divergences of the $(E_{n,\bm{k}} - E_{n',\bm{k}})^{-1}$ or $(E_{n,\bm{k}} - E_{n',\bm{k}})^{-2}$ factors near accidental or symmetry-enforced degeneracies.
However, it should be noted that the diagonalization removes the direct association of eigenvalues with individual bands.

The perturbation-theory expressions for \ac{BC} and \ac{OAM} involve summations over a large number of unoccupied bands.
The summations can suffer from floating-point errors when mixing large and small contributions.
To mitigate this, we employ the Kahan-compensated summation algorithm for all band-resolved accumulations.

\subsection{Computational details}\label{sec: Theoretical: Comp. details}

The crystal structures employed in this study were derived from the experimental lattice parameters available in the literature.
The \ac{DFT} \cite{Hohenberg_PR_136_1964, Kohn_PR_140_1965} based calculations were conducted using the all-electron full-potential package \textsc{WIEN2k} \cite{Blaha_JCP_152_2020} (version 24.1).
\Ac{SCF} electronic structure calculations were executed within the second-variational \ac{SOC} framework \cite{MacDonald_JPCSSP_13_1980}, and all calculations were non-spin-polarized.
The exchange and correlation functional utilized was the \ac{PBE} functional \cite{Perdew_PRL_77_1996}.
The \ac{LAPW} basis-set size was set by the product $\min(R_\text{MT})K_\text{max}=8$ in all calculations.
In this context, $K_\text{max}$ denotes the magnitude of the largest reciprocal lattice vector used in the interstitial plane-wave expansion (plane-wave cutoff), while $R_\text{MT}$ represents the muffin-tin radius for each atomic sphere.
High-derivative local orbitals (not to be confused with \acp{HELO}) were not utilized in the calculations, as they are not compatible with \texttt{OPTIC}.

Additional numerical parameters set during initialization include $G_{\text{max}}$, which controls the plane-wave cutoff for the Fourier expansion of the charge density, the $I_{\text{FFT}}$ parameter, which scales the size of the real-space mesh used for fast Fourier transforms, and $l_{\text{vns}}$, the maximum angular momentum used in the evaluation of the nonspherical matrix elements.
These parameters were chosen using the accurate initialization flag \texttt{-prec~2n} and were the same for all materials, $G_{\text{max}}=20$, $I_{\text{FFT}}=3$, and $l_{\text{vns}}=6$.
Specific details for each material (including the muffin-tin radii, number of valence electrons, and the $k$ mesh) are reported in the corresponding subsections.

The convergence criterion for the total energy in the electronic \ac{SCF} loop was established at $10^{-4}$~Ry, while the criterion for charge convergence was set at $10^{-3}$~e.
Unless otherwise stated, the basis set was augmented by introducing empty states up to 10~Ry above the Fermi energy during the initial scalar-relativistic step in \texttt{LAPW1}. 
This was followed by a second-variational step in \texttt{LAPWSO} with eigenvalues truncated at 7~Ry.
Since this limit is an absolute energy rather than an energy relative to the Fermi energy, it lies 6.2$-$7.0~Ry above the Fermi energy, depending on the material.

Topological invariants were evaluated by analyzing the flow of \acp{HWCC} between \ac{TRIM} points in reciprocal space. This calculation was performed for the energy-separated manifold of highest occupied bands using the corresponding module of \textsc{BerryPI} \cite{GomezBastidas_CPC_292_2023, Ahmed_CPC_184_2013}.

To facilitate a comparative analysis between regimes of weak and strong \ac{SOC}, its strength was artificially scaled by a factor of 0.21 relative to its physical value in the \texttt{LAPWSO} module of \textsc{WIEN2k}.
Since the \ac{SOC} strength scales as $1/c_0^{2}$, the scaling is implemented by increasing the speed of light in \texttt{LAPWSO} by the factor $1/\sqrt{0.21}$.
This controlled reduction drives the system away from the topological phase by weakening the spin-orbit-induced band inversion and provides a trivial reference state for comparison.
Unless otherwise stated in the text, in the subsequent \texttt{OPTIC} calculations used to generate optical matrix elements (\texttt{case.mommat2[up/dn]} files), the maximum energy in \texttt{case.inop} was set to the same upper limit as in \texttt{LAPWSO} to ensure that all relevant empty states contributing to the perturbation-theory sums were included.
Band-resolved quantities such as the \ac{BC}, \ac{SBC}, and \ac{OAM} are overlaid on top of the band structure as follows. Energies and band-resolved values are interpolated linearly along each band between the computed $k$ points.
Each state is then represented by a Gaussian spot, scaled in $k$ so that the spot is round in the figure, and the contributions of all states are added. Degenerate and nearly degenerate states therefore contribute their summed value, while states separated by more than the spot size remain distinct.
The spin quantization axis was set along $z$, the $[001]$ direction of the conventional cell. For rhombohedral lattices, \textsc{WIEN2k} expects this direction as $[111]$ in rhombohedral coordinates.

For the \ce{MoS2} comparison in Table~\ref{tab:MoS2 BC and OAM methods comparison}, maximally localized Wannier functions were constructed with \textsc{Wannier90} (version 3.1.0) \cite{Pizzi_JPCM_32_2020} from the \textsc{WIEN2k} eigenstates through the \textsc{wien2wannier} interface \cite{Kunes_CPC_181_2010}, and the \ac{BC} and \ac{OAM} were interpolated with \textsc{WannierBerri} (version 26.10) \cite{Tsirkin_nCM_7_2021}.

The plane-wave reference calculations for \ce{MoS2} in Table~\ref{tab:MoS2 BC and OAM methods comparison} were performed with \textsc{VASP} (version 6.6.1) \cite{Kresse_PRB_47_1993, Kresse_CMS_6_1996, Kresse_PRB_54_1996} using projector augmented-wave $GW$ potentials \cite{Blochl_PRB_50_1994, Kresse_PRB_59_1999}.

The Wannier calculation for \ce{MoS2} was repeated with \textsc{Quantum ESPRESSO} (version 7.6) \cite{Giannozzi_JPCM_21_2009, Giannozzi_JPCM_29_2017}.
This code was chosen because its \texttt{pw2wannier90} interface directly computes the matrix elements of the Hamiltonian between cell-periodic Bloch functions at neighbouring $k$ points (\texttt{seedname.uHu}), which the interpolation of the \ac{OAM} requires \cite{Lopez_PRB_85_2012}, whereas most other interfaces, including those of \textsc{WIEN2k} and \textsc{VASP}, provide only the band energies and overlaps \cite{Tsirkin_nCM_7_2021}.
The calculation used the same structure, the \ac{PBE} functional with \ac{SOC}, and fully relativistic norm-conserving pseudopotentials \cite{Hamann_PRB_88_2013} from the PseudoDojo library (version 0.4, standard accuracy) \cite{vanSetten_CPC_226_2018}, which include the Mo $4s$ and $4p$ semicore states.
The plane-wave cutoffs were 92~Ry for the wave functions and 368~Ry for the density.
The \ac{SCF} cycle and the non-self-consistent calculation of 40 bands used a $12 \times 12 \times 1$ $k$ mesh, and the Wannier functions were constructed from the same 22 bands and projections as in the \textsc{WIEN2k} calculation.

\section{Results and discussion}

\subsection{Berry curvature}

\subsubsection{\ce{MoS2} monolayer}

\begin{figure}[tb]
    \centering\includegraphics[width=\textwidth]{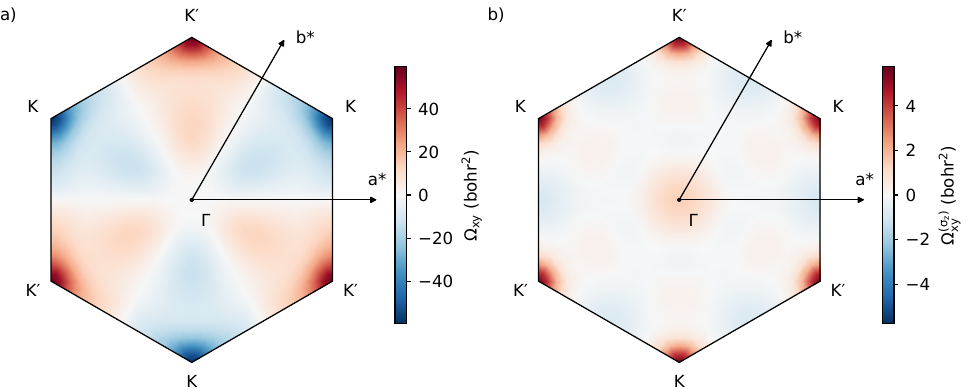}
    \caption{\ce{MoS2} monolayer ($P\bar{6}m2$): (a) Total Berry curvature $\Omega_{xy}(\bm{k})$ and (b) \acl{SBC} $\Omega^{(\sigma_{z})}_{xy}(\bm{k})$ of the occupied states in the two-dimensional \ac{BZ}.}
    \label{fig:MoS2}
\end{figure}

As a preliminary illustration, the total \ac{BC} $\Omega_{xy}(\bm{k})$ defined by Eq.~\eqref{eq:Omega(k) total general} and the \ac{SBC} $\Omega^{(\sigma_z)}_{xy}(\bm{k})$ of all occupied states were computed for a well known system, the \ce{MoS2} monolayer.
The results presented in Fig.~\ref{fig:MoS2} agree qualitatively with those reported by \citet{Feng_PRB_86_2012} based on maximally localized Wannier functions, with the same sign pattern and symmetry.
The peak values at $K$ are about 10\% (\ac{BC}) and 20\% (\ac{SBC}) smaller than theirs, which could be attributed to the different structure, since \citet{Feng_PRB_86_2012} used a theoretically optimized structure.
The \ac{BC} shows odd symmetry in $k$ space, i.e., $\Omega_{xy}(\bm{k})=-\Omega_{xy}(-\bm{k})$, which is consistent with the presence of \ac{TRS} and the absence of inversion symmetry.
A distinguishing characteristic of the \ac{SBC} is even symmetry in $k$ space, i.e., $\Omega^{(\sigma_z)}_{xy}(\bm{k})=\Omega^{(\sigma_z)}_{xy}(-\bm{k})$. \citet{Feng_PRB_86_2012} explained this difference by noting that both $\hat{\sigma}_{z}$ and $\Omega_{xy}(\bm{k})$ change sign under \ac{TRS}.
This difference in symmetry characteristics between the \ac{BC} and \ac{SBC} has also been reported previously for other materials \cite{Quar_arXiv_1901.05651_2019, Jain_JAP_135_2024}.

\ce{MoS2} is a useful system for testing convergence of perturbation-theory sums because the band edges have substantial $d$ character, which typically increases the number of unoccupied bands required for convergence.
This can be related to couplings to higher angular-momentum channels (for example $f$-like character) at higher energy.
Similar slow convergence behaviour is known, for example, from $GW$ calculations of \ce{ZnO} \cite{Ren_PRM_5_2021} and from effective-mass calculations \cite{Rubel_CPC_261_2021}.
Comparing calculations with a limited number of bands to a converged reference using \acp{HELO} (see Table~\ref{tab:MoS2 BC and OAM methods comparison}) shows that the \ac{BC} is already converged to about 0.2\% in the \textsc{WIEN2k} setup with high-energy bands but without \acp{HELO}.
This is expected because the \ac{BC} sum is weighted by the factor $(E_{n,\bm{k}} - E_{n',\bm{k}})^{-2}$, so high-energy contributions decay rapidly.
The cross-code difference in the \ac{BC} (\ac{LAPW} vs plane-wave \textsc{VASP}) does not exceed 1\%, and the \ac{BC} obtained by Wannier interpolation \cite{Pizzi_JPCM_32_2020, Tsirkin_nCM_7_2021, Kunes_CPC_181_2010} agrees with the reference within 0.4\% when based on \textsc{WIEN2k} and within about 1\% when based on \textsc{Quantum ESPRESSO}.

\begin{table}[t]
    \caption{\ce{MoS2} monolayer ($P\bar{6}m2$): Band-resolved \ac{BC} $\Omega_{xy,n}$  and \ac{OAM} $L_{xy,n}$ computed at point $K$ using various software and methods.
    Calculations are presented at the band edges, \acf{VBE} and \acf{CBE}, as well as the first band below and the first band above the edges. In the footnotes, $E_\text{max}-E_\text{F}$ is the energy of the highest band included in the sum over states, relative to the Fermi energy $E_\text{F}$. The most accurate values, obtained with \acp{HELO}, are shown in bold.}
    \label{tab:MoS2 BC and OAM methods comparison}
    \begin{ruledtabular}
        \begin{tabular}{l c c c c}
        Software & \multicolumn{4}{c}{Band index} \\
            & \ac{VBE}$\,-\,1$ & \ac{VBE} & \ac{CBE} & \ac{CBE}$\,+\,1$ \\
        \hline
        $\Omega_{xy,n}$ (bohr$^2$)\\
        \textsc{WIEN2k} + \textsc{BerryCPT}\footnotemark[1]  & $-$28.42 & $-$34.23 & 29.75 & 24.24\\
        \textsc{WIEN2k} with \acp{HELO} + \textsc{BerryCPT}\footnotemark[2] & \textbf{$-$28.44} & \textbf{$-$34.29} & \textbf{29.75} & \textbf{24.19} \\
        \textsc{WIEN2k} + \textsc{w2w} + \textsc{W90} + \textsc{WannierBerri}\footnotemark[3] & $-$28.33 & $-$34.18 & 29.74 & 24.19 \\
        \textsc{VASP} + \textsc{BerryCPT}\footnotemark[4] & $-$28.34 & $-$34.19 & 29.59 & 24.06\\
        \textsc{QE} + \textsc{W90} + \textsc{WannierBerri}\footnotemark[5] & $-$28.17 & $-$33.93 & 29.45 & 23.99\\
        \hline
        $L_{xy,n}$ ($\hbar$)\\
        \textsc{WIEN2k} + \textsc{BerryCPT}\footnotemark[1]  & $-$3.83 & $-$4.05 & $-$2.04 & $-$1.84\\
        \textsc{WIEN2k} with \acp{HELO} + \textsc{BerryCPT}\footnotemark[2] & \textbf{$-$3.97} & \textbf{$-$4.18} & \textbf{$-$2.03} & \textbf{$-$1.82} \\
        \textsc{WIEN2k} + \textsc{w2w} + \textsc{W90} + \textsc{WannierBerri}\footnotemark[3] & $-$2.00 & $-$2.20 & $-$2.10 & $-$1.92 \\
        \textsc{VASP} + \textsc{BerryCPT}\footnotemark[4] & $-$3.87 & $-$4.07 & $-$2.05 & $-$1.83\\
        \textsc{QE} + \textsc{W90} + \textsc{WannierBerri}\footnotemark[5] & $-$3.97 & $-$4.17 & $-$2.12 & $-$1.91\\
        \end{tabular}
    \end{ruledtabular}
    \begin{minipage}{\textwidth} 
        \renewcommand{\baselinestretch}{1}\selectfont 
        \footnotetext[1]{480 bands, without \acp{HELO}, $E_\text{max}-E_\text{F}\approx 95$~eV.}
        \footnotetext[2]{1832 bands, with \acp{HELO}, $E_\text{max}-E_\text{F}\approx 2.9$~keV.}
        \footnotetext[3]{22 Wannier functions from Mo-$d$ and S-$p$ projections on 14 occupied and 8 unoccupied spinor bands, without disentanglement. \texttt{seedname.uHu} constructed indirectly from the same 22 bands, as a sum over intermediate states, using \texttt{mmn2uHu}.}
        \footnotetext[4]{1024 bands, $E_\text{max}-E_\text{F}\approx 160$~eV.}
        \footnotetext[5]{Wannier functions as in footnote c, \texttt{seedname.uHu} computed directly by \texttt{pw2wannier90}.}
    \end{minipage}
\end{table}

The magnitude of the \ac{BC} at $K$ can be understood within the two-band model of \citet{Xiao_PRL_108_2012}, which describes the band edges of \ce{MoS2} at $K$ as massive Dirac fermions.
Reducing the sum in Eq.~\eqref{eq:Omega(n,k,alpha,beta)-PT} to the two band-edge states $n$ and $n'$ of the same spin gives $\Omega_{xy,n}(K) \approx -2\hbar^2 \operatorname{Im}[v_{x,nn'}v_{y,n'n}]/E_\text{g}^2$, where $E_\text{g}$ is the gap between them.
At $K$ the velocity matrix elements between the conduction (c) and valence (v) band edges are chiral \cite{Xiao_PRL_108_2012}, with $v_{y,\text{cv}} = \mathbbm{i}\, v_{x,\text{cv}}$ in our labelling of the valleys.
This gives $\Omega_{xy,\text{c}}(K) = -\Omega_{xy,\text{v}}(K) \approx 2\hbar^2|v_{x,\text{cv}}|^2/E_\text{g}^2$.
Separating the coupling between the two band edges in the inverse effective mass \cite{Rubel_CPC_261_2021} gives $1/m^*_\text{c} - 1/m_0 \approx 2|v_{x,\text{cv}}|^2/E_\text{g} + \Delta$ for the conduction band and $1/m^*_\text{v} - 1/m_0 \approx -2|v_{x,\text{cv}}|^2/E_\text{g} + \Delta$ for the valence band, where $\Delta$ collects the couplings to all other bands and is assumed to be the same for both band edges.
Subtracting the two expressions eliminates the free-electron term and $\Delta$, $1/m^*_\text{c} - 1/m^*_\text{v} \approx 4|v_{x,\text{cv}}|^2/E_\text{g}$, which leads to
\begin{equation}\label{eq:Omega two-band}
    \Omega_{xy,\text{c}}(K) = -\Omega_{xy,\text{v}}(K) \approx \frac{\hbar^2}{2\mu E_\text{g}},
\end{equation}
where $\mu= [(m^*_\text{c})^{-1} - (m^*_\text{v})^{-1}]^{-1}$ is the reduced in-plane effective mass of the two bands at $K$ with $m^*_\text{c}>0$ and $m^*_\text{v}<0$.
Within a valley the valence and conduction bands therefore have opposite \ac{BC}, as seen in Table~\ref{tab:MoS2 BC and OAM methods comparison}.
At $K'$ the chirality changes to $v_{y,\text{cv}} = -\mathbbm{i}\, v_{x,\text{cv}}$, which reverses the sign of the \ac{BC} in Eq.~\eqref{eq:Omega two-band}, as required by time-reversal symmetry.
Equation~\eqref{eq:Omega two-band} should not be overgeneralized to bands where the chiral relationship between velocity matrix elements is not fulfilled.

For \ce{MoS2}, the effective masses at $K$ are $0.47m_0$ for the \ac{CBE} and $-0.55m_0$ for the \ac{VBE}, which gives $\mu=0.25m_0$.
With $E_\text{g}=1.70$~eV, Eq.~\eqref{eq:Omega two-band} gives $|\Omega_{xy}|=31$~bohr$^2$, compared to the computed values of 30~bohr$^2$ for the \ac{CBE} and $-34$~bohr$^2$ for the \ac{VBE} (Table~\ref{tab:MoS2 BC and OAM methods comparison}).
\citet{Xiao_PRL_108_2012} obtained similar values from a two-band fit to first-principles bands.
The difference between the two bands, which in the two-band limit would have $\Omega_{xy,\text{c}} = -\Omega_{xy,\text{v}}$, reflects couplings to other bands.

Material-specific computational details: The structure was created by isolating a monolayer from the experimental structure of bulk 2H-\ce{MoS2} (space group $P6_{3}/mmc$, No.~194) \cite{Bronsema_ZaaC_540_1986}, keeping the bulk lattice parameter $a=3.160$~\r{A} and the positions of the atoms within the layer.
The monolayer has space group $P\bar{6}m2$ (No.~187) and is separated from its periodic images by 9.1~\r{A} of vacuum.
The muffin-tin radii $R_\text{MT}$ were 2.31~bohr for Mo and 2.09~bohr for S.
The valence electron counts were 14 for Mo ($4s^{2}4p^{6}4d^{5}5s^{1}$) and 6 for S ($3s^{2}3p^{4}$).
A $\Gamma$-centred $12 \times 12 \times 1$ $k$ mesh was used in the \ac{SCF} cycle and a denser $30 \times 30 \times 1$ mesh for mapping the \ac{BC}.
The reference calculation in Table~\ref{tab:MoS2 BC and OAM methods comparison} used a basis set extended by 6 \acp{HELO} per angular momentum $l$, for $l$ up to 3 on Mo and up to 2 on S, which covers the dipole-allowed channels $l\pm1$ of the Mo $d$ and S $p$ states \cite{Laskowski_PRB_85_2012, Rubel_CPC_261_2021}. The \acp{HELO} were initialized after the \ac{SCF} cycle with \texttt{x\_nmr -mode in1 -nodes 6}, and all eigenvalues were retained in \texttt{LAPW1}, \texttt{LAPWSO}, and \texttt{OPTIC}.
The effective masses at $K$ were obtained from the same calculation with \textsc{mstar} \cite{Rubel_CPC_261_2021}.

\subsubsection{Strong topological insulator \ce{Bi2Se3} ($R\bar{3}m$)}

\begin{figure}[tb]
    \centering
    \includegraphics{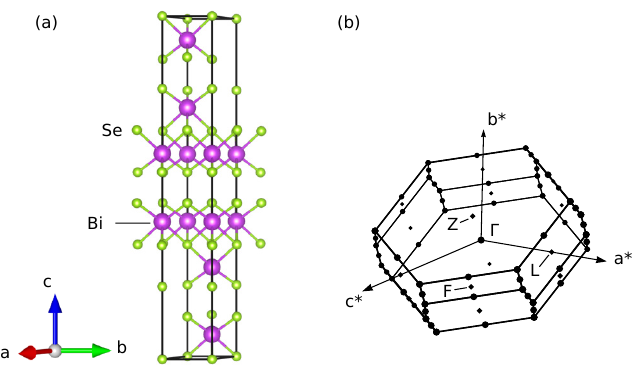}
    \caption{\ce{Bi2Se3} ($R\bar{3}m$): (a) Conventional unit cell and (b) primitive \ac{BZ} with the high-symmetry $k$ points labelled.}
    \label{fig:fig-Bi2Se3_R-3m-struct}
\end{figure}

We examine \ce{Bi2Se3}, a paradigmatic example of a topological insulator that has been theoretically predicted with topological invariants characterized through \ac{DFT} simulations \cite{Zhang_NP_5_2009} and experimentally validated \cite{Xia_NP_5_2009, Hsieh_N_460_2009}.
The crystal structure is shown in Fig.~\ref{fig:fig-Bi2Se3_R-3m-struct}(a).
Because \ce{Bi2Se3} is a centrosymmetric nonmagnetic material, symmetry requires the total \ac{BC} to vanish throughout the \ac{BZ}, so the conventional \ac{BC} texture does not provide useful band-resolved information in this case \cite{Xiao_RMP_82_2010}.
It is therefore interesting to examine how the \ac{SBC}, which is not constrained to vanish by the same symmetries, evolves when the material undergoes a topological phase transition.
To observe distinct phases, we compare two \ac{SOC} regimes, one with physical \ac{SOC} and one at its reduced magnitude, and analyze the resulting changes in the band- and $k$-resolved \ac{SBC}.
For reference, the corresponding topological invariants of these two regimes are known from the standard analysis of the evolution of \acp{HWCC} between \ac{TRIM} points, which yields a $\mathbb{Z}_2=(1;000)$ phase at physical \ac{SOC} and a trivial $\mathbb{Z}_2=(0;000)$ phase at the reduced \ac{SOC} \cite{GomezBastidas_CPC_292_2023}.

\begin{figure}[tb]
    \centering
    \includegraphics{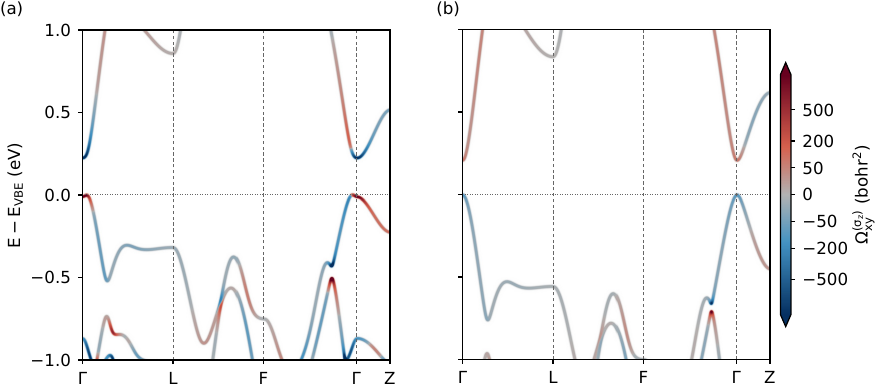}
    \caption{\ce{Bi2Se3} ($R\bar{3}m$): Band structure along the high-symmetry lines of the \ac{BZ} [see Fig.~\ref{fig:fig-Bi2Se3_R-3m-struct}(b)] overlaid with the band-resolved \ac{SBC} $\Omega^{(\sigma_{z})}_{xy,n}(\bm{k})$ for (a) physical and (b) reduced \ac{SOC} strength.
    The \ac{SOC}-driven band inversion associated with the topological phase transition is evident in the vicinity of the $\Gamma$ point.
    A corresponding reversal of the \ac{SBC} sign near $\Gamma$ is observed between the two \ac{SOC} scenarios.
    A nonlinear colour scale $\mathrm{sign}(\Omega)|\Omega|^{1/2}$ saturated at $\pm10^3$~bohr$^2$ was applied to highlight low-intensity features. The length of the $\Gamma\!-\!L$ path segment is 0.467~bohr$^{-1}$.}
    \label{fig:Bi2Se3_R-3m-sbc}
\end{figure}

Figure~\ref{fig:Bi2Se3_R-3m-sbc}(a) shows the results with the physical \ac{SOC} strength.
The \ac{SBC} is largest at avoided crossings and at the band edges near $\Gamma$, where the direct bulk gap is located, as expected from the energy denominator in Eq.~\eqref{eq:Omega(s_z,n,k,alpha,beta)-PT}.
At $\Gamma$, the last valence and the first conduction bands carry \ac{SBC} of nearly equal magnitude and opposite sign ($+1107$ and $-1132$~bohr$^2$).
Since exchanging $n$ and $n'$ in Eq.~\eqref{eq:Omega(s_z,n,k,alpha,beta)-PT} reverses the sign of each term, this near cancellation indicates that the \ac{SBC} of the band edges is dominated by their mutual coupling, and the two edge states behave as a two-level system.
A sign change of the band-resolved \ac{SBC} near the band edges was also reported by \citet{Farzaneh_PRM_4_2020} for the $\Omega^{(\sigma_x)}_{zy}$ component, obtained with an intermediate Wannier interpolation step.
Open-source implementations based on Wannier interpolation are available \cite{Qiao_PRB_98_2018}, but to our knowledge none derives the band-resolved \ac{SBC} directly from the first-principles electronic structure without an intermediate Wannier or tight-binding step.

When the \ac{SOC} is reduced and the material becomes a trivial insulator [Fig.~\ref{fig:Bi2Se3_R-3m-sbc}(b)], the band dispersion visually changes only slightly, but the \ac{SBC} of both band edges at $\Gamma$ reverses its sign.
Within the two-level picture this is a direct consequence of the band inversion.
The \ac{SOC} exchanges the Bi- and Se-derived $p_z$ states of opposite parity between the valence and conduction bands at $\Gamma$ \cite{Zhang_NP_5_2009}, and the sign of the \ac{SBC} follows the state rather than the band index.
The sign reversal is confined to the vicinity of $\Gamma$, within about 0.03 to 0.07~bohr$^{-1}$ along the in-plane directions and along $\Gamma\!-\!Z$, and farther away the \ac{SBC} has the same sign in both phases.
This extent is comparable to the region of inverted bands in the $k\cdot p$ model of \citet{Zhang_NP_5_2009}, whose mass term changes sign at about 0.04~bohr$^{-1}$ in the basal plane and 0.09~bohr$^{-1}$ along $k_z$.
The band-resolved \ac{SBC} therefore shows not only that the bands are inverted at $\Gamma$, which already follows from the change of the $\mathbb{Z}_2$ index, but also over which part of the \ac{BZ} the inversion extends.
While this inversion is not by itself a topological invariant, it is a well-known hallmark of the $\mathbb{Z}_2$ phase transition in \ce{Bi2Se3}, which makes the \ac{SBC} near $\Gamma$ a useful diagnostic of \ac{SOC}-driven band inversion.

Material-specific computational details: The structure (space group $R\bar{3}m$, No.~166) was taken from the experimental study of \citet{Nakajima_JPCS_24_1963}.
The muffin-tin radii $R_\text{MT}$ were 2.30~bohr for Bi and 2.00~bohr for Se.
The valence electron counts were 15 for Bi ($5d^{10}6s^{2}6p^{3}$) and 16 for Se ($3d^{10}4s^{2}4p^{4}$).
A shifted $5 \times 5 \times 5$ $k$ mesh was used in the \ac{SCF} cycle.

\subsubsection{Trivial insulator \ce{Bi2Se3} ($Pnma$)}

\begin{figure}[tb]
    \centering
    \includegraphics{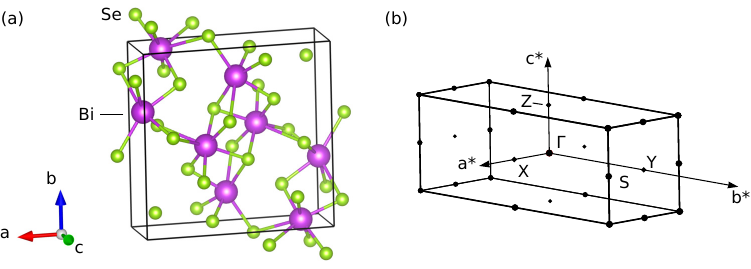}
    \caption{\ce{Bi2Se3} ($Pnma$): (a) Unit cell and (b) \ac{BZ} with the high-symmetry $k$ points labelled.}
    \label{fig:Bi2Se3_Pnma-struct}
\end{figure}

The sign reversal of the \ac{SBC} found for \ce{Bi2Se3} coincides with two changes made at once, the band inversion and the reduction of the \ac{SOC} strength.
A reversal caused by the band inversion should be absent in a material that remains trivial when the \ac{SOC} is reduced, whereas a reversal caused by the scaling of the \ac{SOC} alone should appear there as well.
Separating the two requires a trivial insulator with the same atomic \ac{SOC}, and the most direct choice is the same compound in a different crystal structure.
We therefore examine the orthorhombic polymorph of \ce{Bi2Se3} (space group $Pnma$, No.~62, Fig.~\ref{fig:Bi2Se3_Pnma-struct}), which occurs as the mineral guanajuatite \cite{MediavillaMartinez_PRB_111_2025} and has been obtained in the laboratory by quenching from high pressure \cite{Atabaeva_K_18_1973, MediavillaMartinez_PRB_111_2025} and by electrodeposition \cite{Souza_PCCP_25_2023}.
Similarly to the $R\bar{3}m$ phase, it is centrosymmetric and nonmagnetic, so the total \ac{BC} vanishes while the \ac{SBC} does not.
The TopoMat database classifies this structure as topologically trivial \cite{Wu_MCA_TopoMat_2019}, and we use the same experimental structure as TopoMat.
To confirm the trivial character within our computational setup, we analyzed the evolution of \acp{HWCC} in the six planes $k_i=0$ and $k_i=1/2$ ($i=1,2,3$) that pass through the \ac{TRIM} points, at physical and reduced \ac{SOC} strength (Figs.~\ref{figSI:Bi2Se3_Pnma-HWCC-full-SOC} and \ref{figSI:Bi2Se3_Pnma-HWCC-red-SOC} of the supplementary material).
In every plane and at both \ac{SOC} strengths, a reference line can be drawn such that no \ac{HWCC} crosses it, which gives $\mathbb{Z}_2=(0;000)$ in both cases.

\begin{figure}[tb]
    \centering
    \includegraphics{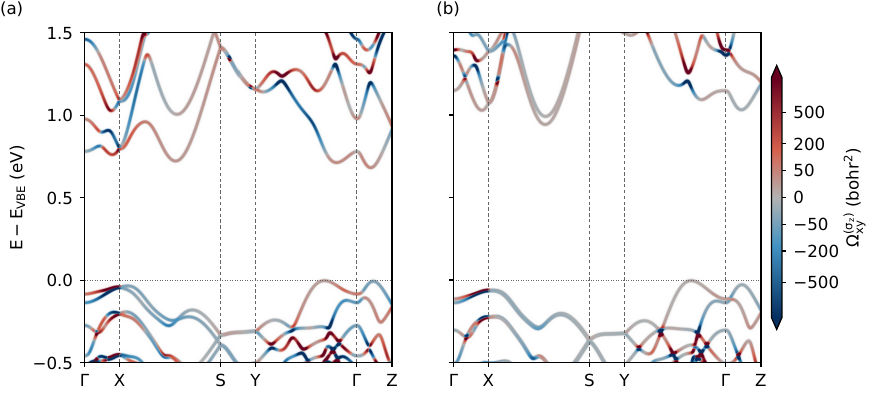}
    \caption{\ce{Bi2Se3} ($Pnma$): Band structure along the high-symmetry lines of the \ac{BZ} [see Fig.~\ref{fig:Bi2Se3_Pnma-struct}(b)] overlaid with the band-resolved \ac{SBC} $\Omega^{(\sigma_{z})}_{xy,n}(\bm{k})$ for (a) physical and (b) reduced \ac{SOC} strength.
    The \ac{SOC}-driven \ac{SBC}  inversion between the band edges is not observed.
    The colour scale settings are identical to those in Fig.~\ref{fig:Bi2Se3_R-3m-sbc}.}
    \label{fig:Bi2Se3_Pnma-sbc}
\end{figure}

Figure~\ref{fig:Bi2Se3_Pnma-sbc} compares the band-resolved \ac{SBC} of the $Pnma$ phase at the two \ac{SOC} strengths.
Reducing the \ac{SOC} widens the minimum direct gap, located on the $\Gamma\!-\!Z$ line, from 0.69 to 1.06~eV.
The \ac{SBC} of the top valence band keeps its sign at nearly all $k$ points, and the few exceptions involve either small values or the vicinity of the band degeneracy at $X$.
The first conduction band keeps its sign along most of the path as well.
At the minimum direct gap, the valence band retains its sign while the \ac{SBC} of the conduction band decreases to nearly zero and changes sign, so the simultaneous reversal of both edge states seen in the $R\bar{3}m$ phase (Fig.~\ref{fig:Bi2Se3_R-3m-sbc}) does not occur.
The local sign changes in the conduction band are consistent with its coupling to the next conduction band, which at reduced \ac{SOC} lies much closer in energy than the valence band and therefore dominates the energy denominator in Eq.~\eqref{eq:Omega(s_z,n,k,alpha,beta)-PT}.
Overall, the band-edge \ac{SBC} of the $Pnma$ phase is much weaker than that of the $R\bar{3}m$ phase with the same atomic \ac{SOC}, in line with the wider separation of its edge states.

Material-specific computational details: The structure was taken from the experimental study of \citet{Atabaeva_K_18_1973} as deposited in the Crystallography Open Database (entry 9013424) \cite{Grazulis_NAR_40_2011}.
The muffin-tin radii and valence electron counts were the same as for the $R\bar{3}m$ phase, and a shifted $3 \times 7 \times 3$ $k$ mesh was used in the \ac{SCF} cycle.
Because the larger cell contains more bands, empty states were included up to 5~Ry above the Fermi energy in \texttt{LAPW1} and up to 1.9~Ry in \texttt{LAPWSO}, which keeps the evaluation of the momentum matrix elements affordable.

\subsubsection{Strong topological insulator \ce{Sb2TeSe2}}

\begin{figure}[tb]
    \centering
    \includegraphics{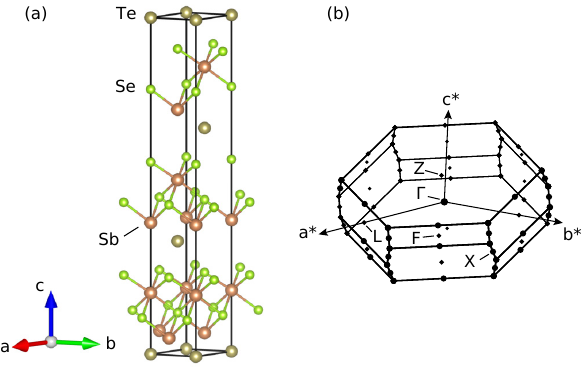}
    \caption{\ce{Sb2TeSe2} ($R3m$): (a) Conventional unit cell and (b) primitive \ac{BZ} with the high-symmetry $k$ points labelled.}
    \label{fig:Sb2TeSe2_R3m-struct}
\end{figure}

We now direct our attention to \ce{Sb2TeSe2}, a material belonging to the noncentrosymmetric space group $R3m$ (No.~160).
The crystal structure and the primitive \ac{BZ} with the selected $k$ points are presented in Fig.~\ref{fig:Sb2TeSe2_R3m-struct}.
The TopoMat database \cite{Wu_MCA_TopoMat_2019} lists \ce{Sb2TeSe2} as a strong topological insulator with $\mathbb{Z}_2 = (1;000)$.
There are several reports of successful synthesis of \ce{Sb2TeSe2} \cite{Teramoto_JPCS_19_1961, Andriamihaja_RCM_22_1985, Chen_AFM_34_2024}.

To confirm the topological insulator phase at physical \ac{SOC} strength and the trivial phase under reduced \ac{SOC}, we performed \ac{HWCC} evolution calculations.
At physical \ac{SOC}, we observe a gapless \ac{HWCC} flow in the planes $k_i=0$ that pass through the \ac{TRIM} points (see Fig.~\ref{figSI:Sb2TeSe2_R3m-HWCC-full-SOC} of the supplementary material), indicating a winding of the \acp{HWCC} across the \ac{BZ}.
In contrast, the \ac{HWCC} flow in the planes $k_i=1/2$ is gapped, therefore yielding $\mathbb{Z}_2 = (1;000)$, characteristic of a strong topological insulator.
Under reduced \ac{SOC}, the \ac{HWCC} flow becomes gapped in all six planes (see Fig.~\ref{figSI:Sb2TeSe2_R3m-HWCC-red-SOC} of the supplementary material), indicating a trivial insulator phase.
This confirms a \ac{SOC}-driven topological phase transition.

\begin{figure}[tb]
    \centering
    \includegraphics{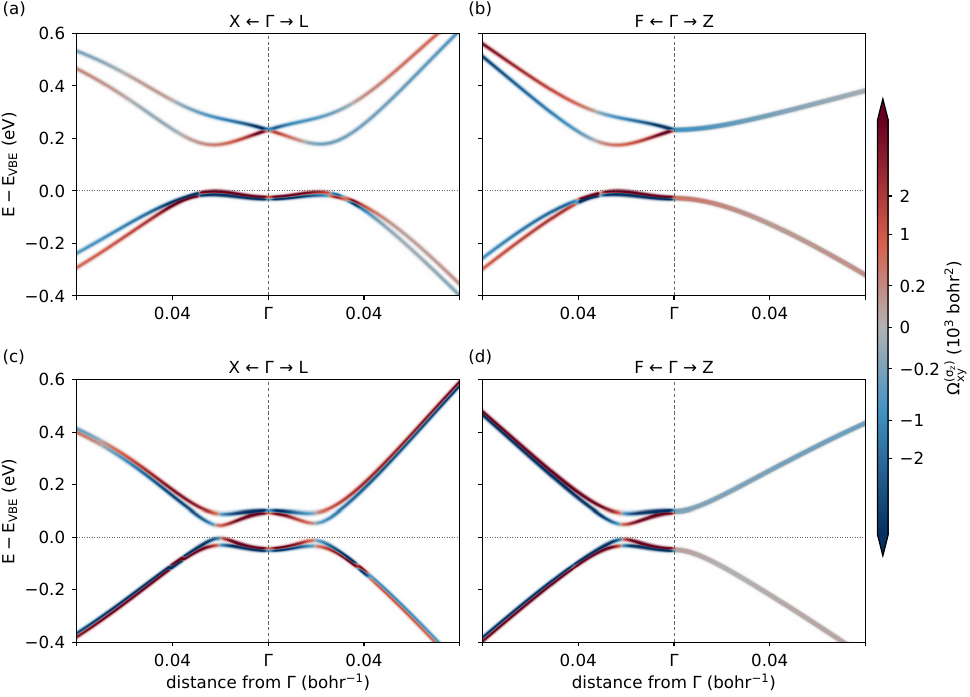}
    \caption{\ce{Sb2TeSe2} ($R3m$): Band structure in the vicinity of $\Gamma$ along the high-symmetry lines of the \ac{BZ} [see Fig.~\ref{fig:Sb2TeSe2_R3m-struct}(b)] overlaid with the band-resolved \ac{SBC} $\Omega^{(\sigma_{z})}_{xy,n}(\bm{k})$ for physical (a,b) and reduced (c,d) \ac{SOC} strength.}
    \label{fig:Sb2TeSe2_R3m-sbc-near-G}
\end{figure}

The band structure is shown in Fig.~\ref{fig:Sb2TeSe2_R3m-sbc-near-G} near $\Gamma$ where the band gap occurs (the full band structure is plotted in Fig.~\ref{figSI:Sb2TeSe2_R3m-sbc} of the supplementary material).
Bands are spin-split when the $k$ path is not aligned with the polar axis ($z$ in this case).
The double-well shape with spin splitting is characteristic of a Rashba-Dresselhaus splitting.
The Kramers degeneracy holds only at \ac{TRIM} points.
This makes \ce{Sb2TeSe2} fundamentally different from \ce{Bi2Se3} ($R\bar{3}m$).

Because the bands are spin-split, the \ac{SBC} of each band edge now contains the coupling to its spin partner in addition to the coupling across the gap. 
The partner term dominates the band-resolved \ac{SBC} in Fig.~\ref{fig:Sb2TeSe2_R3m-sbc-near-G} and hides the sign change that the inversion of the band order should produce when the \ac{SOC} is scaled.

\begin{figure}[tb]
    \centering
    \includegraphics{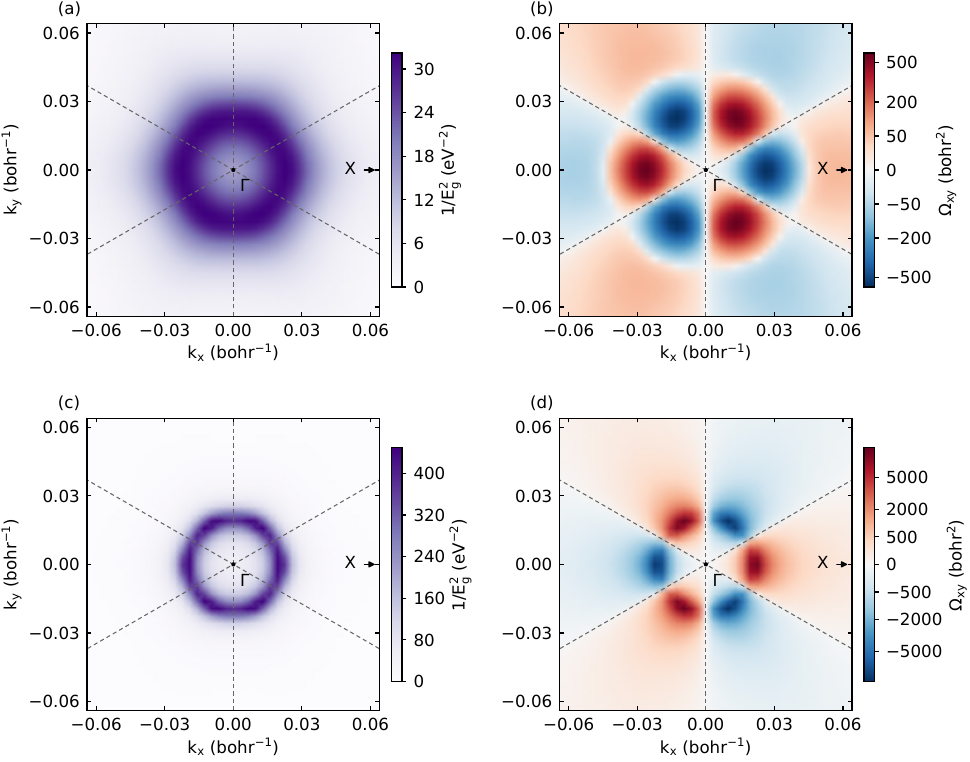}
    \caption{\ce{Sb2TeSe2} ($R3m$): (a,c) $E_\text{g}^{-2}$, where $E_\text{g}$ is the direct gap between the highest valence and the lowest conduction band, and (b,d) total \ac{BC} $\Omega_{xy}(\bm{k})$ of the occupied states in the plane through $\Gamma$ perpendicular to the polar axis, for physical (a,b) and reduced (c,d) \ac{SOC} strength.
    The $k_x$ axis points along $\Gamma\!-\!X$. 
    Dashed lines mark the vertical mirror planes, where $\Omega_{xy}$ vanishes. 
    Values are interpolated linearly between the points of a $41\times41$ grid.
    The \ac{BC} colour scale is proportional to $\mathrm{sign}(\Omega_{xy})|\Omega_{xy}|^{1/2}$.}
    \label{fig:Sb2TeSe2_R3m-tot-BC-map}
\end{figure}

Without inversion symmetry the \ac{BC} is no longer required to vanish at every $\bm{k}$, which makes the $k$-resolved total \ac{BC} of the occupied states a usable marker of the band inversion. 
Since the interband terms are antisymmetric in the band indices, all couplings among occupied states cancel in this sum, including those between spin partners, and only the coupling across the gap remains, as in Eq.~\eqref{eq:Omega(k,alpha,beta) total PT}. 
Symmetry still constrains the total \ac{BC}, because $\Omega_{xy}$ is odd under the vertical mirror planes of $R3m$ and under time reversal.
It therefore vanishes along $\Gamma\!-\!L$, $\Gamma\!-\!F$ and $\Gamma\!-\!Z$, which lie in mirror planes, but not along $\Gamma\!-\!X$.
Thus we map $\Omega_{xy}$ in the plane through $\Gamma$ perpendicular to the polar axis (Fig.~\ref{fig:Sb2TeSe2_R3m-tot-BC-map}).

At physical \ac{SOC}, the smallest direct gap $E_\text{g}$ lies on a nearly circular ring of radius 0.02~bohr$^{-1}$ around $\Gamma$ formed by the Rashba extrema [Fig.~\ref{fig:Sb2TeSe2_R3m-tot-BC-map}(a)]. 
The total \ac{BC} is concentrated on the same ring and forms six lobes of alternating sign separated by the mirror planes [Fig.~\ref{fig:Sb2TeSe2_R3m-tot-BC-map}(b)]. 
This threefold alternation is the counterpart of the opposite \ac{BC} at $K$ and $K'$ in the \ce{MoS2} monolayer [Fig.~\ref{fig:MoS2}(a)], and both patterns are dictated by time reversal and the vertical mirror planes.
Under reduced \ac{SOC} the ring of the smallest gap shrinks only slightly, but $E_\text{g}^{-2}$ grows by a factor of 14 and the largest \ac{BC} by a factor of 15 [Fig.~\ref{fig:Sb2TeSe2_R3m-tot-BC-map}(c,d)], as expected from the $E_\text{g}^{-2}$ scaling of the interband \ac{BC}.

The two maps differ qualitatively in the radial direction. At physical \ac{SOC}, $\Omega_{xy}$ changes sign on a second ring of radius 0.04~bohr$^{-1}$, and outside it each lobe takes the sign that the reduced-\ac{SOC} map has in the same direction.
Along $\Gamma\!-\!X$, for instance, the \ac{BC} is negative inside this ring and positive outside, whereas under reduced \ac{SOC} it stays positive across the whole map.
We attribute the inner disk to the region where the band order is inverted.
The inversion in \ce{Sb2TeSe2} is thus confined to a small neighbourhood of $\Gamma$ that contains the Rashba extrema, and the total \ac{BC} outside it has the sign of the trivial phase.

Material-specific computational details: The structure was taken from the experimental data in SpringerMaterials \cite{Villars_SpringerMaterials_sd_1903132}.
The muffin-tin radii $R_\text{MT}$ were 2.35~bohr for Sb, Te, and Se.
The valence electron counts were 15 for Sb ($4d^{10}5s^{2}5p^{3}$), 16 for Te ($4d^{10}5s^{2}5p^{4}$), and 16 for Se ($3d^{10}4s^{2}4p^{4}$).
A shifted $5 \times 5 \times 5$ $k$ mesh was used in the \ac{SCF} cycle.

\subsection{Orbital angular momentum validation}

\subsubsection{\ce{MoS2} monolayer}\label{Sec:OAM:MoS2}

The band-resolved \ac{OAM} of the \ce{MoS2} monolayer at the $K$ point obtained with \textsc{BerryCPT} and with \textsc{WannierBerri} is compared in Table~\ref{tab:MoS2 BC and OAM methods comparison}, where the \textsc{WIEN2k} calculation with \acp{HELO} serves as the reference.
The \ac{OAM} converges more slowly with the number of bands than the \ac{BC}, since its sum scales as $(E_{n,\bm{k}} - E_{n',\bm{k}})^{-1}$.
Without \acp{HELO} the residual error reaches 3.5\% for the valence bands, and the cross-code difference (\ac{LAPW} vs plane-wave) is about 1\%.

The reference values can be understood by separating the itinerant and intra-atomic contributions to the \ac{OAM}.
Keeping only the coupling between the valence and conduction band edges, $n$ and $n'$, in Eqs.~\eqref{eq:Omega(n,k,alpha,beta)-PT} and \eqref{eq:L(alpha,beta,n,k) PT}, both sums contain the same product of velocity matrix elements, which gives
\begin{equation}\label{eq:L-Omega two-band}
    L_{xy,n}(\bm{k}) \approx -\,\frac{m_0}{\hbar}(E_{n,\bm{k}}-E_{n',\bm{k}})\,\Omega_{xy,n}(\bm{k}),
\end{equation}
a relation equivalent to the one derived by \citet{Xiao_PRL_99_2007} for the orbital magnetic moment in a two-band model with particle-hole symmetry.
The same two-band model describes the band edges of \ce{MoS2} at $K$ \cite{Xiao_PRL_108_2012}.
At $K$, the direct gap between band edges of the same spin is 1.70~eV for the \ac{VBE} and \ac{CBE} and 1.85~eV for the \ac{VBE}$\,-\,1$ and \ac{CBE}$\,+\,1$.
With these gaps and the reference \ac{BC} values, Eq.~\eqref{eq:L-Omega two-band} gives $L_{xy}\approx-1.86\hbar$ for the \ac{CBE} and $-1.65\hbar$ for the \ac{CBE}$\,+\,1$, within 10\% of the reference values, so the \ac{OAM} of the conduction bands is reconstructed well from the \ac{BC} and the gap alone.
For the \ac{VBE}, Eq.~\eqref{eq:L-Omega two-band} gives $L_{xy}\approx-2.15\hbar$, about half of the reference value of $-4.18\hbar$.
The difference of about $-2\hbar$, found for both valence bands, corresponds to the intra-atomic \ac{OAM} $m_l\hbar$ of the Mo $d_{x^2-y^2} - \mathbbm{i}\,d_{xy}$ orbital with magnetic quantum number $m_l=-2$ that dominates the valence band at $K$, whereas the conduction band is formed by Mo $d_{z^2}$ orbitals with $m_l=0$ \cite{Xiao_PRL_108_2012}.
Equation~\eqref{eq:L-Omega two-band} therefore captures only the itinerant part of the \ac{OAM}.
The same relation underlies the use of the \ac{OAM} measured by \ac{CD}-\ac{ARPES} as a proxy for the \ac{BC} \cite{Yao_PRB_77_2008}.
Applied to the reference \ac{OAM}, it would overestimate the \ac{BC} at $K$ by a factor of about 2 for the two valence bands of \ce{MoS2} and by about 10\% for the conduction bands, because the intra-atomic contribution to the \ac{OAM} has no counterpart in the \ac{BC}.

Combining Eq.~\eqref{eq:L-Omega two-band} with Eq.~\eqref{eq:Omega two-band} we can express the itinerant part of the \ac{OAM} at $K$ through the reduced mass as
\begin{equation}\label{eq:L-itin two-band}
    L^\text{itin}_{xy,n}(K) \approx -\hbar\,\frac{m_0}{2\mu}.
\end{equation}
As with Eq.~\eqref{eq:Omega two-band}, this expression relies on the chiral relation between the velocity matrix elements of the band edges, and its sign reverses at $K'$.
Unlike the \ac{BC}, the itinerant \ac{OAM} has the same sign and magnitude in the valence and conduction bands, which is set by their reduced mass.
This is the counterpart of the result of \citet{Xiao_PRL_99_2007} that the orbital magnetic moment at the band edge equals the Bohr magneton with the free-electron mass replaced by the effective mass.
\citet{Passos_SP_20_2026} recently showed that this result is a special case of a more general upper bound on the magnitude of the orbital magnetic moment of a low-lying Bloch manifold.
With the effective masses quoted after Eq.~\eqref{eq:Omega two-band}, Eq.~\eqref{eq:L-itin two-band} gives $L^\text{itin}_{xy}\approx-2.0\hbar$ for both the \ac{CBE} and the \ac{VBE}, close to the values of $-1.86\hbar$ and $-2.15\hbar$ obtained above from Eq.~\eqref{eq:L-Omega two-band} and the computed \ac{BC}.
This accounts for the \ac{OAM} of the \ac{CBE}, whereas the \ac{OAM} of the \ac{VBE} is about twice as large (Table~\ref{tab:MoS2 BC and OAM methods comparison}), the difference being the intra-atomic part discussed above.

The Wannier functions constructed from the \textsc{WIEN2k} bands reproduce these bands within 19~meV along the $\Gamma\!-\!M\!-\!K\!-\!\Gamma$ path, and the resulting \ac{BC} agrees closely with the reference (Table~\ref{tab:MoS2 BC and OAM methods comparison}).
The \ac{OAM} of the conduction bands also agrees well, whereas the \ac{OAM} of the valence bands is close to the two-band estimate of Eq.~\eqref{eq:L-Omega two-band} and therefore only about half of the reference value.
This discrepancy is not a limitation of the Wannier functions themselves.
It originates from the matrix elements of the Hamiltonian between cell-periodic Bloch functions at neighbouring $k$ points (\texttt{seedname.uHu}), which the interpolation of the \ac{OAM} requires in addition to the band energies and overlaps \cite{Lopez_PRB_85_2012}.
The Wannier interfaces of \textsc{WIEN2k} and \textsc{VASP} do not provide these matrix elements, so the matrix elements were constructed with the \texttt{mmn2uHu} utility of \textsc{WannierBerri} as a sum over intermediate bands \cite{Tsirkin_nCM_7_2021}.
This sum was limited to the 22 bands of the Wannier window and thus omits the couplings to states at higher and lower energies that contribute to the intra-atomic part.
Extending the sum to 288 bands (with all added bands above the window) recovers only about half of the missing \ac{OAM} of the valence bands, whereas the \ac{OAM} of the conduction bands changes little.
When the \texttt{pw2wannier90} interface of \textsc{Quantum ESPRESSO} is used to compute the same matrix elements directly, an equivalent set of 22 Wannier functions recovers the full \ac{OAM} of the valence bands, including the intra-atomic part.
Since a close match between the Wannier and first-principles band structures does not validate these matrix elements, the convergence of the \ac{OAM} has to be verified separately whenever the matrix elements are constructed from a sum over bands.

\subsubsection{\ce{WSe2} monolayer}

\ce{WSe2} is a semiconducting \acl{TMDC} with strong \ac{SOC}.
In the monolayer, the lack of inversion symmetry combined with \ac{SOC} couples the spin and valley degrees of freedom, which leads to a giant spin splitting of the valence band at $K$ and to valley Hall and spin Hall effects predicted by theory \cite{Xiao_PRL_108_2012, Zhu_PRB_84_2011, Feng_PRB_86_2012}.
Valley-selective optical excitation and the valley Hall effect have since been observed in monolayer dichalcogenides \cite{Mak_NP_10_2016}.
The \ac{BC} and \ac{SBC} of monolayer \ce{WSe2} follow the same pattern as in the \ce{MoS2} monolayer (Fig.~\ref{fig:MoS2}) \cite{Feng_PRB_86_2012}.
In bulk 2H-\ce{WSe2}, adjacent layers are related by inversion, so that the $K$ valley of one layer coincides with the $K'$ valley of the next and the total \ac{BC} vanishes, although each layer retains its own, hidden \ac{BC} \cite{Cho_PRL_121_2018}.
The same layer locking preserves spin polarization of bulk bands within each layer \cite{Riley_NP_10_2014}.
Because photoemission is surface sensitive and the layers are only weakly coupled, \ac{ARPES} on bulk \ce{WSe2} probes mainly the topmost layer, which behaves much like an isolated monolayer \cite{Riley_NP_10_2014, Cho_PRL_121_2018, Cho_SR_11_2021}.
\Ac{CD}-\ac{ARPES} is not a direct measure of the \ac{OAM} of the initial state, since the final state also affects the signal, but it reflects the \ac{OAM} when the photon energy is not too low \cite{Cho_PRL_121_2018, Cho_SR_11_2021}.
This makes the \ac{CD}-\ac{ARPES} data of \citet{Cho_PRL_121_2018} and \citet{Cho_SR_11_2021} a qualitative test for the band-resolved \ac{OAM} computed here.

\begin{figure}[tb]
    \centering
    \includegraphics{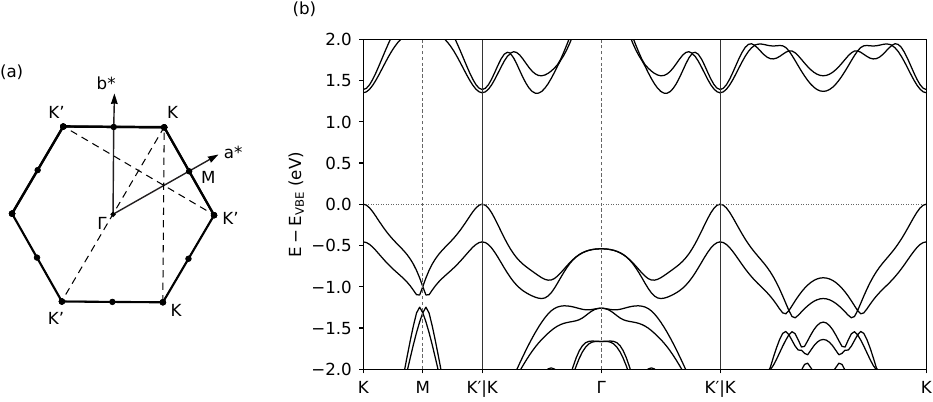}
    \caption{\ce{WSe2} monolayer ($P\bar{6}m2$): (a) \ac{BZ} with the $k$-path segments shown as dashed lines.
    (b) Band structure with \ac{SOC}.
    Disconnected segments are separated by the solid vertical lines.}
    \label{fig:WSe2-bands}
\end{figure}

Figure~\ref{fig:WSe2-bands} shows the \ac{BZ} with the $k$-path segments used in the comparison with experiment and the band structure along them.
At $K$ and $K'$, \ac{SOC} splits the \ac{VBE} and the \ac{VBE}$\,-\,1$ by 0.46~eV, as in the calculations of \citet{Zhu_PRB_84_2011} and close to the splitting of about 0.5~eV measured in bulk \ce{WSe2} \cite{Riley_NP_10_2014}.
Here and below, the band edges refer to $K$, because the conduction band minimum lies between $\Gamma$ and $K$, 6~meV below the conduction band at $K$.

\begin{figure}[t]
    \centering
    \includegraphics{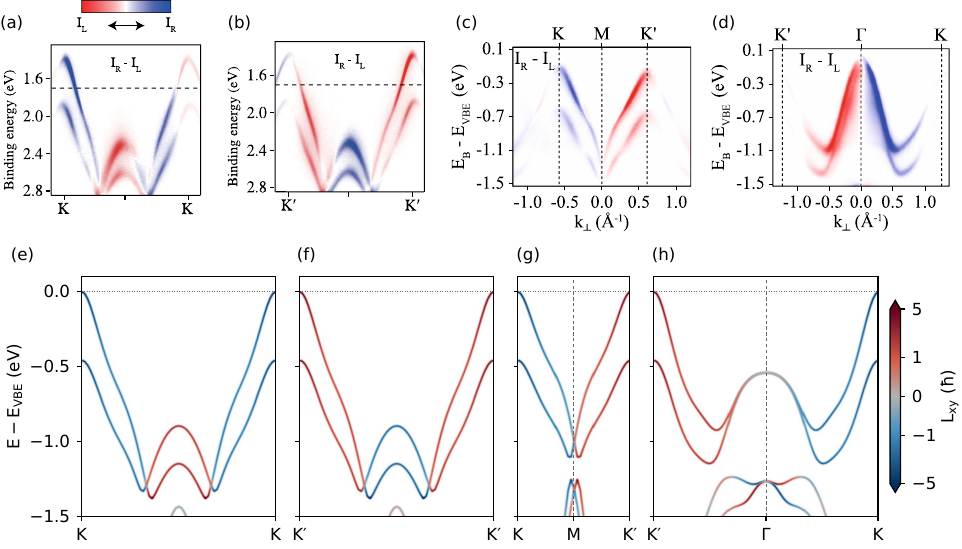}
    \caption{\ce{WSe2} monolayer ($P\bar{6}m2$): (a-d) Raw \ac{CD}-\ac{ARPES} intensities $I_\text{R} - I_\text{L}$, without subtraction of the experimental-geometry contribution, measured along various $k$-path segments in the \ac{BZ}. 
    Panels (a,b) are adapted with permission from \citet{Cho_PRL_121_2018}.
    Copyright (2018) by the American Physical Society. 
    Panels (c,d) are adapted from \citet{Cho_SR_11_2021} under the Creative Commons Attribution 4.0 International License.
    (e-h) Band-resolved \ac{OAM} $L_{xy,n}(\bm{k})$ in the valence band for the same $k$-path segments. 
    Positive values are blue in (a-d) and red in (e-h).}
    \label{fig:WSe2-oam}
\end{figure}

Figure~\ref{fig:WSe2-oam} compares the \ac{CD}-\ac{ARPES} data of \citet{Cho_PRL_121_2018} and \citet{Cho_SR_11_2021} with the band-resolved \ac{OAM} $L_{xy,n}(\bm{k})$ of the upper valence bands along the same cuts.
Similar to the \ac{BC}, $L_{xy}$ changes sign under time reversal and under the vertical mirror planes of the monolayer, which leads to opposite signs at $K$ and $K'$.
As a result, $L_{xy}$ is even about the middle of the $K\!-\!K$ and $K'\!-\!K'$ cuts and odd about $M$ and $\Gamma$ points on the $K\!-\!M\!-\!K'$ and $K'\!-\!\Gamma\!-\!K$ cuts [Fig.~\ref{fig:WSe2-oam}(e-h)].
Along the $K\!-\!K$ and $K'\!-\!K'$ cuts, $L_{xy}$ changes sign where the cut crosses the $\Gamma\!-\!M$ lines, on which the bands are doubly degenerate and the \ac{OAM} of each pair vanishes, and the symmetric part of the measured \ac{CD} changes sign at the same place \cite{Cho_PRL_121_2018}.
The maps in Fig.~\ref{fig:WSe2-oam}(a-d) are raw differences $I_\text{R} - I_\text{L}$ and include a contribution from the experimental geometry, which \citet{Cho_PRL_121_2018} and \citet{Cho_SR_11_2021} removed by symmetry.
This contribution does not change the trends along the first three cuts.
Along $K'\!-\!\Gamma\!-\!K$ it dominates the raw map [Fig.~\ref{fig:WSe2-oam}(d)], which has the same signs as the computed $L_{xy}$ but exaggerates the \ac{CD} near $\Gamma$, and after its subtraction the remaining \ac{CD} is weaker near $\Gamma$ and extends up to $K$ \cite{Cho_SR_11_2021}, in closer agreement with our calculation.
\citet{Cho_PRL_121_2018} label as $K$ the valley in which the valence states carry an intra-atomic \ac{OAM} of $+2\hbar$, as in Ref.~\citenum{Xiao_PRL_108_2012}, which is $K'$ in our labelling.
Their colour scale also shows positive \ac{CD} ($I_\text{R} > I_\text{L}$) in blue, whereas positive $L_{xy}$ is red in our plots.
With both conventions taken into account, the measured \ac{CD} and the computed $L_{xy}$ have the same sign, in agreement with the proportionality between the symmetric part of the \ac{CD} and the \ac{OAM} reported by \citet{Cho_PRL_121_2018}.

Equation~\eqref{eq:Omega two-band} applies to \ce{WSe2} as to \ce{MoS2}.
The effective masses at $K$ are $-0.35m_0$ for the \ac{VBE} and $0.28m_0$ for the \ac{CBE}$\,+\,1$.
These two bands have the same spin, because the spin order of the conduction bands is reversed with respect to \ce{MoS2} \cite{Liu_PRB_88_2013}.
With the gap of 1.39~eV between them and $\mu=0.16m_0$, Eq.~\eqref{eq:Omega two-band} gives $|\Omega_{xy}|=63$~bohr$^2$, compared with the computed $-63$~bohr$^2$ for the \ac{VBE} and 58~bohr$^2$ for the \ac{CBE}$\,+\,1$, so the two-band estimate again lies within 10\% of both values.
The computed \ac{BC} of all four bands at $K$ agrees in magnitude within 2\% with the first-principles values of \citet{Feng_PRB_86_2012}, and \citet{Xiao_PRL_108_2012} obtained 60~bohr$^2$ for the \ac{VBE} and \ac{CBE}$\,+\,1$ from a two-band fit to first-principles bands.
A model that reproduces the band dispersion should therefore give a \ac{BC} of this size, whereas the tight-binding \ac{BC} of about 11~bohr$^2$ shown by \citet{Cho_PRL_121_2018, Cho_SR_11_2021} for the upper valence band is much smaller.

The \ac{OAM} follows the pattern found for \ce{MoS2} (Sec.~\ref{Sec:OAM:MoS2}).
For the \ac{VBE} and the \ac{CBE}$\,+\,1$, Eq.~\eqref{eq:L-itin two-band} gives $L^\text{itin}_{xy}\approx-3.2\hbar$.
This is close to the computed $L_{xy}=-2.9\hbar$ of the \ac{CBE}$\,+\,1$ and equal to the itinerant part of the \ac{VBE} obtained from the computed \ac{BC} and the gap of 1.39~eV with Eq.~\eqref{eq:L-Omega two-band}.
The remaining $-1.8\hbar$ of the computed $L_{xy}=-5.0\hbar$ of the \ac{VBE} is the intra-atomic part, close to the $-2\hbar$ found for \ce{MoS2}.
The \ac{VBE}$\,-\,1$ has nearly the same intra-atomic part, so the $0.8\hbar$ difference between the two valence bands is mostly itinerant and follows from the larger gap and smaller \ac{BC} of the \ac{VBE}$\,-\,1$, whereas the conduction bands, formed by W $d_{z^2}$ orbitals with $m_l=0$ \cite{Xiao_PRL_108_2012}, have no intra-atomic part, which confirms the decomposition.
The total \ac{OAM} of the \ac{VBE} is larger than in \ce{MoS2} because the reduced mass of the \ac{VBE} and \ac{CBE}$\,+\,1$ is smaller than that of the \ce{MoS2} band edges ($0.16m_0$ compared with $0.25m_0$), which increases the itinerant part, while the intra-atomic part is similar in the two materials.
The intra-atomic part of the valence bands is comparable to the local \ac{OAM} of $(1.5\!-\!1.6)\hbar$ reported by \citet{Cho_PRL_121_2018, Cho_SR_11_2021}, which \citet{Cho_SR_11_2021} computed from atomic-orbital coefficients.
This explains why their value is about one third of ours.

The \ac{OAM} also contributes to the Zeeman shift of a band in a magnetic field.
For a field $B_z$ normal to the layer, the shift is $\Delta E_n = g_n \mu_\text{B} B_z$, where $\mu_\text{B}$ is the Bohr magneton and the Land\'e $g$ factor
\begin{equation}\label{eq:g-factor}
    g_n = \frac{L_{xy,n}}{\hbar} + \langle \hat{\sigma}_z \rangle_n
\end{equation}
combines the $z$ components of the orbital ($L_{xy,n}$) and spin contributions \cite{Zhang_CPL_40_2023}.
The band edges of \ce{WSe2} at $K$ are nearly spin-pure \cite{Xiao_PRL_108_2012}: spin down ($\langle \hat{\sigma}_z \rangle_n \approx -1$) for the \ac{VBE} and the \ac{CBE}$\,+\,1$ and spin up ($\langle \hat{\sigma}_z \rangle_n \approx +1$) for the \ac{CBE}.
The computed $L_{xy}$ values of $-5.0\hbar$ for the \ac{VBE}, $-2.9\hbar$ for the \ac{CBE}$\,+\,1$ and $-2.0\hbar$ for the \ac{CBE} thus correspond to $g=-6.0$, $-3.9$ and $-1.0$, respectively, in agreement with the magnitudes of 6.1, 3.84 and 0.86 obtained from magneto-optical measurements with an uncertainty of 0.1 \cite{Robert_PRL_126_2021}.
Earlier \ac{DFT} results, compiled in Ref.~\citenum{Robert_PRL_126_2021}, differ from ours by less than 0.2.
In contrast to the \ac{CD}-\ac{ARPES} comparison, this test is quantitative, and it is sensitive to the intra-atomic part of the \ac{OAM}, without which $|g|$ of the \ac{VBE} would be only about 4.

Material-specific computational details: The structure was created by isolating a monolayer from the experimental structure of bulk 2H-\ce{WSe2} (space group $P6_{3}/mmc$, No.~194) reported by \citet{Schutte_JSSC_70_1987} as deposited in the Crystallography Open Database (entry 9012193) \cite{Grazulis_NAR_40_2011}, keeping the bulk lattice parameter $a=3.282$~\r{A} and the positions of the atoms within the layer.
The monolayer has space group $P\bar{6}m2$ (No.~187) and is separated from its periodic images by 15~\r{A} of vacuum.
The muffin-tin radii $R_\text{MT}$ were 2.35~bohr for W and 2.26~bohr for Se.
The valence electron counts were 28 for W ($4f^{14}5s^{2}5p^{6}5d^{4}6s^{2}$) and 16 for Se ($3d^{10}4s^{2}4p^{4}$).
A $\Gamma$-centred $12 \times 12 \times 1$ $k$ mesh was used in the \ac{SCF} cycle.
The values at $K$ discussed in the text, including the effective masses obtained with \textsc{mstar} \cite{Rubel_CPC_261_2021}, were computed with a basis set extended by 6 \acp{HELO} per angular momentum $l$, for $l$ up to 3 on W and Se, initialized as for \ce{MoS2}.
The $l=4$ \acp{HELO} that \texttt{x\_nmr} generates on W because of its $4f$ semicore states were removed, since \texttt{LAPW1} supports local orbitals only up to $l=3$.

\subsubsection{Chiral topological semimetal \ce{CoSi}}

\begin{figure}[ht]
    \centering
    \includegraphics{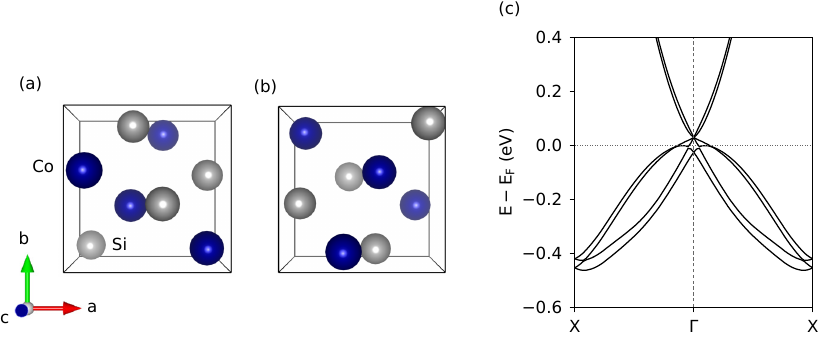}
    \caption{\ce{CoSi} ($P2_1 3$): Atomic configuration of enantiomers A (a) and B (b), labelled as in \citet{Brinkman_PRL_132_2024}.
    (c) Band structure with \ac{SOC}.}
    \label{fig:CoSi-struct-bands}
\end{figure}

Cobalt silicide (\ce{CoSi}) is a nonmagnetic semimetal that belongs to the B20 structure, classified as a noncentrosymmetric cubic chiral crystal (space group $P2_{1}3$, No.~198).
This material has been extensively investigated through both theoretical and experimental approaches, and is characterized as a topological semimetal.
It features symmetry-protected multifold band crossings with large Chern numbers at $\Gamma$ and $R$ and long surface Fermi arcs \cite{Huber_PRB_109_2024, Yuan_SA_5_2019, Rao_N_567_2019, PshenaySeverin_JPCM_30_2018}.
\citet{Yang_PNAS_120_2023} computed the \ac{OAM} texture of \ce{CoSi} and related B20 compounds from a tight-binding Hamiltonian in a basis of atomic-orbital-like Wannier functions and found a monopole-like locking of the \ac{OAM} to the momentum around the multifold crossings.
Their study emphasizes the \ac{OAM}-induced orbital Hall effect and the orbital magnetoelectric effect.
Notably, the \ac{OAM} is attributed to the chiral structure rather than to the \ac{SOC}, which is relatively weak in \ce{CoSi} \cite{Brinkman_PRL_132_2024}.
\citet{Brinkman_PRL_132_2024} measured \ac{CD}-\ac{ARPES} on the two enantiomers, A and B [Fig.~\ref{fig:CoSi-struct-bands}(a,b)], which are related by inversion, and found a \ac{CD} that is odd in $k_x$ along $\Gamma\!-\!X$ and reverses between the enantiomers, which they interpreted as the signature of the monopole-like \ac{OAM} texture.

\begin{figure}[!tbhp]
    \centering
    \includegraphics{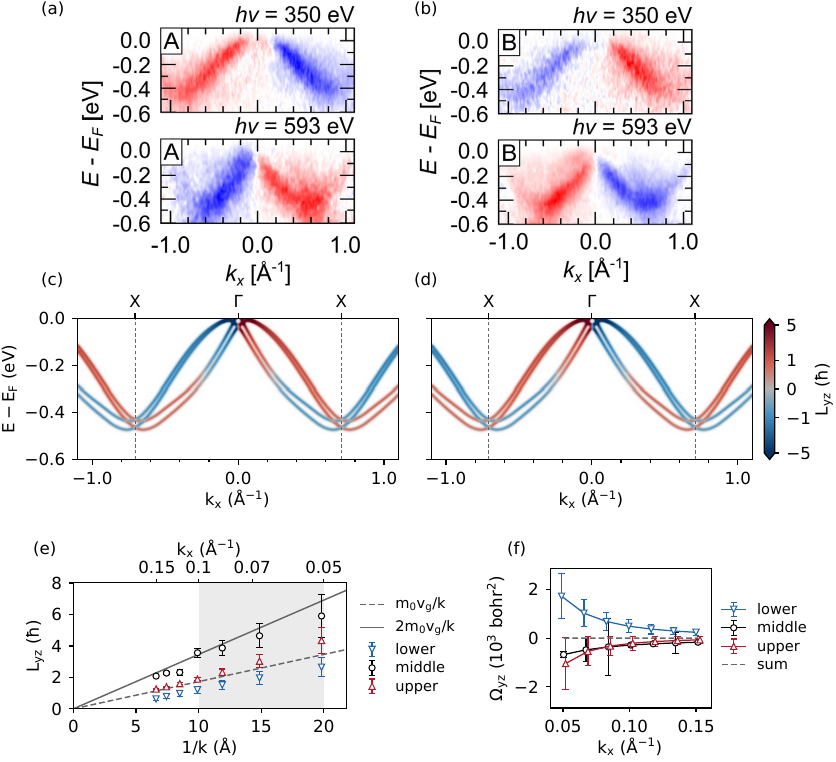}
    \caption{\ce{CoSi} ($P2_1 3$): (a,b) \ac{CD}-\ac{ARPES} signal $I_\text{CD}=I_\text{L}-I_\text{R}$ in band-structure maps along $\Gamma\!-\!X$ in the plane of light incidence ($k_y = 0$), measured with $h \nu = 350$ and 593~eV.
    Adapted with permission from \citet{Brinkman_PRL_132_2024}.
    Copyright (2024) by the American Physical Society.
    (c,d) Band-resolved \ac{OAM} $L_{yz,n}(\bm{k})$ along the same cut ($k_y = k_z = 0$).
    (e) $L_{yz,n}$ and (f) $\Omega_{yz,n}$ of the lower, middle and upper branches of the crossing at $\Gamma$ [Fig.~\ref{fig:CoSi-struct-bands}(c)], averaged over the \ac{SOC}-split pairs (symbols), with whiskers spanning the two bands of each pair.
    In (e), the model lines use $\hbar v_\text{g} = 1.32$~eV\,\r{A} estimated from the energy gap between the outer branches, and the shading marks the range of the comparison in the text.
    In (f), the sum runs over the six bands of the crossing, and the whiskers of the middle branch at 0.10 and 0.12~\r{A}$^{-1}$ lie outside the plotted range.
    Panels (a,c,e,f) correspond to enantiomer A and panels (b,d) to enantiomer B.
    Positive values are blue in (a,b) and red in (c,d).}
    \label{fig:CoSi-oam}
\end{figure}

Figure~\ref{fig:CoSi-oam} compares the \ac{CD}-\ac{ARPES} maps of \citet{Brinkman_PRL_132_2024} for the two enantiomers with the band-resolved \ac{OAM} computed along the same cut through $\Gamma$ in the plane of light incidence.
The band structure along $\Gamma\!-\!X$ [Fig.~\ref{fig:CoSi-struct-bands}(c)] agrees with the first-principles bands reported by \citet{Miki_PRL_134_2025}. 
Along $\Gamma\!-\!X$ the \ac{OAM} pseudovector is parallel to $\bm{k}$, so that $L_{yz}$ is its only nonzero component \cite{Yang_PNAS_120_2023, Brinkman_PRL_132_2024}.
Near $\Gamma$, all branches that emerge from the multifold crossing, including the upper branch above the Fermi energy (not shown in Fig.~\ref{fig:CoSi-oam}), carry the same sign of $L_{yz}$ on each side of $\Gamma$, and $|L_{yz}|$ grows toward the crossing roughly as $1/k$, exceeding $2\hbar$ in all branches within 0.05~\r{A}$^{-1}$ of $\Gamma$.
Such values cannot come from the Co $3d$ orbitals, whose intra-atomic \ac{OAM} is at most $2\hbar$, so near the crossing the \ac{OAM} is dominated by its itinerant part, whereas in the valence bands of \ce{MoS2} and \ce{WSe2} at $K$ the intra-atomic part was a substantial fraction of the total.
The size of the itinerant part follows from the linear dispersion near the crossing.
In the isotropic model $\hat{H}=\hbar v_\text{g}\,\bm{k}\cdot\hat{\bm{S}}$ of the threefold crossing without \ac{SOC}, with spin-1 matrices $\hat{\bm{S}}$ \cite{Tang_PRL_119_2017}, where $v_\text{g}$ is the group velocity of the lower and upper branches [Fig.~\ref{fig:CoSi-struct-bands}(c)], Eq.~\eqref{eq:L(alpha,beta,n,k) PT} gives an \ac{OAM} parallel to $\bm{k}$, of magnitude $m_0 v_\text{g}/k$ for both the lower and upper branches and $2m_0 v_\text{g}/k$ for the middle branch, all of the same sign, so that along $\Gamma\!-\!X$ it appears in $L_{yz}$.
The middle branch is dispersionless in this model, but its \ac{OAM} is set by the interband matrix elements of the velocity operator $v_\text{g}\hat{\bm{S}}$, which couple it to both outer branches, whereas each outer branch couples only to the middle one.
This is the itinerant mechanism of Eqs.~\eqref{eq:L-Omega two-band} and \eqref{eq:L-itin two-band}, in which the \ac{OAM} scales inversely with the energy separation from the coupled band, except that at a crossing this separation is the gap $\hbar v_\text{g} k$ between neighbouring branches, which closes linearly.
With $\hbar v_\text{g}$ taken from the gap $2\hbar v_\text{g} k$ between the outer branches in the computed bands, the model has no free parameter and reproduces the computed $L_{yz}$ of the middle branch within 15\% between 0.05 and 0.1~\r{A}$^{-1}$, after averaging over the \ac{SOC}-split pairs [Fig.~\ref{fig:CoSi-oam}(e)].
The upper branch carries more and the lower branch less than the model predicts for the outer branches, while their average agrees with it within 10\%.
Closer to $\Gamma$, the \ac{SOC} splits the crossing into a twofold and a fourfold level, and the $1/k$ growth continues in each band down to the smallest computed $k$ of 0.017~\r{A}$^{-1}$, with prefactors that differ from those of the model without \ac{SOC}.
Unlike in the two-band relation of Eq.~\eqref{eq:L-Omega two-band}, the itinerant \ac{OAM} at the crossing is not proportional to the \ac{BC}.
The \ac{BC} of the lower branch has the opposite sign to that of the middle and upper branches, and the three sum to zero [Fig.~\ref{fig:CoSi-oam}(f)], whereas the \ac{OAM} has the same sign in all branches and adds up.

The measured \ac{CD} shows the same pattern, with one sign on each side of $\Gamma$ for both branches seen at a given photon energy, and both the measured \ac{CD} and the computed $L_{yz}$ reverse sign from enantiomer A to enantiomer B.
The overall sign of the \ac{CD} cannot be compared with that of $L_{yz}$, since it reverses between 350 and 593~eV for the same enantiomer, which \citet{Brinkman_PRL_132_2024} attribute to the photon-energy dependence of the final state.
The calculation for enantiomer B also tests the implementation, since inversion combined with \ac{TRS} requires $L^\text{B}_{yz}(\bm{k}) = -L^\text{A}_{yz}(\bm{k})$ and identical band energies \cite{Yang_PNAS_120_2023}.
The two calculations follow this relation closely over the bands in Fig.~\ref{fig:CoSi-oam}, with noticeable deviations only near band crossings, where differences of less than 1~meV between the two self-consistent band structures are amplified.

The large \ac{OAM} near $\Gamma$ belongs to states close to the Fermi energy.
Along $\Gamma\!-\!X$, the hole pocket around $\Gamma$ is bounded by the middle branch, which crosses the Fermi energy at 0.03 and 0.09~\r{A}$^{-1}$, where $L_{yz}$ is about $7\hbar$ and $4\hbar$, and stays within 20~meV of the Fermi energy up to about 0.13~\r{A}$^{-1}$.
The orbital magnetoelectric effect predicted by \citet{Yang_PNAS_120_2023} is a Fermi-surface average of the band-resolved \ac{OAM} defined as in Eq.~\eqref{eq:L(alpha,beta,n,k) PT}, so these states contribute to it directly.
Their \ac{OAM} is several times the atomic limit and mostly itinerant, in contrast to the valence bands of \ce{MoS2} at $K$, where the intra-atomic part makes up about half of the \ac{OAM}.
A quantitative estimate requires integrating the \ac{OAM} over the Fermi surface \cite{Yang_PNAS_120_2023}, which is beyond the scope of this work.

Material-specific computational details: The structure was taken from the experimental data in SpringerMaterials \cite{Villars_SpringerMaterials_sd_0378292}.
It corresponds to enantiomer A in the labelling of \citet{Brinkman_PRL_132_2024}, as found by comparing the atomic arrangement with their Fig.~1(a), and enantiomer B was obtained by inversion of all atomic positions [Fig.~\ref{fig:CoSi-struct-bands}(a,b)].
The muffin-tin radii $R_\text{MT}$ were 2.00~bohr for Co and Si.
The valence electron counts were 15 for Co ($3p^{6}3d^{7}4s^{2}$) and 4 for Si ($3s^{2}3p^{2}$).
A $\Gamma$-centred $13 \times 13 \times 13$ $k$ mesh was used in the \ac{SCF} cycle.

\subsubsection{Flat-band kagome metal \ce{CoSn}}

\begin{figure}[ht]
    \centering
    \includegraphics{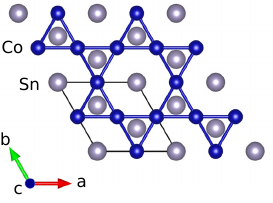}
    \caption{\ce{CoSn} ($P6/mmm$): Co kagome layer with Sn at the centres of the hexagons.
    The Sn atoms above the triangles belong to the Sn layer at $z = c/2$, and thin lines outline the unit cell.}
    \label{fig:CoSn-struct}
\end{figure}

Cobalt stannide (\ce{CoSn}) is a kagome metal with the hexagonal B35 structure (space group $P6/mmm$, No.~191) \cite{Larsson_JAC_240_1996}, in which kagome layers of Co, with Sn at the centres of the hexagons, alternate along the $c$ axis with honeycomb layers of Sn (Fig.~\ref{fig:CoSn-struct}).
The weak coupling between the kagome layers makes its electronic structure quasi-two-dimensional, and the frustrated hopping on the kagome lattice produces nearly dispersionless $d$ bands close to the Fermi energy \cite{Kang_NC_11_2020, Meier_PRB_102_2020, Sales_PRM_5_2021}, which have drawn attention for their effect on transport, orbital magnetism and ultrafast dynamics \cite{Huang_PRL_128_2022, Puntel_PRB_109_2024}.
The \ac{SOC} opens a gap of 76~meV at $\Gamma$ between the flat band and the bottom of the $d_{xz}$ Dirac band, which gives the flat band a nontrivial $\mathbb{Z}_2$ index in the $k_z=0$ plane \cite{Kang_NC_11_2020, Kang_NP_21_2024}.
\ce{CoSn} shows no magnetic order, as \ce{^{119}Sn} M\"ossbauer spectra reveal no magnetic hyperfine field down to 8~K \cite{Haeggstroem_JPC_35_1974}, no phase transition is observed down to 0.4~K, and the heat capacity does not depend on an applied magnetic field \cite{Sales_PRM_5_2021}.
It therefore preserves \ac{TRS}, which together with inversion symmetry makes every band a Kramers pair, so the total \ac{OAM} and \ac{BC} vanish at every $\bm{k}$.
\citet{Kang_NP_21_2024} argued that the out-of-plane spin nevertheless remains a good quantum number owing to the quasi-two-dimensional electronic structure, so that each spin sector carries a hidden \ac{OAM} and \ac{BC} of opposite sign, concentrated near the \ac{SOC} gap.
They probed this hidden \ac{OAM} with spin-resolved \ac{CD}-\ac{ARPES} and compared it with a tight-binding model of the Co $d_{xz}$ and $d_{yz}$ orbitals.
Unlike \ce{WSe2} and \ce{CoSi}, where the \ac{OAM} itself is nonzero, \ce{CoSn} therefore tests the spin-projected \ac{OAM} of Eq.~\eqref{eq:L(s_z up,alpha,beta,n,k) PT} against a measurement in a centrosymmetric metal.

\begin{figure}[!tbhp]
    \centering
    \includegraphics{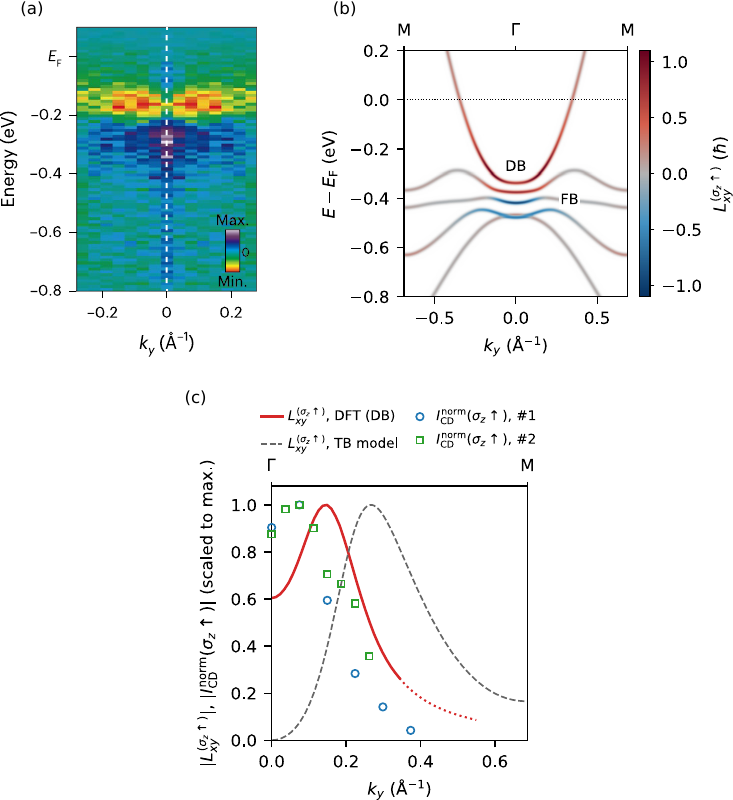}
    \caption{\ce{CoSn} ($P6/mmm$): (a) Spin-resolved \ac{CD}-\ac{ARPES} signal $I_\text{CD}(\sigma_z{\uparrow}) = I_\text{CR}(\sigma_z{\uparrow}) - I_\text{CL}(\sigma_z{\uparrow})$ in the spin-up channel along $\Gamma\!-\!M$ ($k_y$), measured with $h\nu = 70$~eV ($k_z = 0$).
    Adapted with permission from \citet{Kang_NP_21_2024}.
    Copyright (2024) Springer Nature Limited.
    (b) Band structure along $M\!-\!\Gamma\!-\!M$ ($k_z = 0$) with the spin-projected \ac{OAM} $L^{(\sigma_z\uparrow)}_{xy,n}(\bm{k})$ summed over each Kramers pair.
    DB and FB mark the $d_{xz}$ Dirac and flat bands, identified by comparison with the first-principles bands of \citet{Kang_NP_21_2024}.
    (c) $|L^{(\sigma_z{\uparrow})}_{xy,n}|$ of the Dirac band along $\Gamma\!-\!M$ compared with the tight-binding (TB) \ac{OAM} of the Dirac band and with the normalized \ac{CD} $I^\text{norm}_\text{CD}(\sigma_z{\uparrow}) = [I_\text{CR}(\sigma_z{\uparrow}) - I_\text{CL}(\sigma_z{\uparrow})]/[I_\text{CR}(\sigma_z{\uparrow}) + I_\text{CL}(\sigma_z{\uparrow})]$ measured on two samples, both taken from \citet{Kang_NP_21_2024}, with each curve scaled to its maximum.
    The \ac{DFT} curve is dotted where the Dirac band lies above the Fermi energy, and the measured values are averaged over $\pm k_y$.}
    \label{fig:CoSn-oam}
\end{figure}

Figure~\ref{fig:CoSn-oam} compares the spin-resolved \ac{CD}-\ac{ARPES} map of \citet{Kang_NP_21_2024} with the spin-projected \ac{OAM} computed along the same direction in the $k_z = 0$ plane probed by the experiment.
The Dirac and flat bands are identified by their dispersion and ordering, which match the first-principles bands of \citet{Kang_NP_21_2024}, and their computed energy separation of 81~meV at $\Gamma$, which \ac{SOC} opens from a twofold degenerate level, agrees with the measured \ac{SOC} gap of 76~meV.
A third band lies between them, which \citet{Kang_NP_21_2024} also obtained in their calculation but did not observe, since their experimental geometry selects the $d_{xz}$ states.
We keep the computed Fermi energy as the reference, so the bands lie about 0.16~eV below the measured ones, and within 0.2~\r{A}$^{-1}$ of $\Gamma$ the computed Dirac band rises twice as steeply as the measured one \cite{Kang_NP_21_2024}.
Near $\Gamma$, the Dirac and flat bands carry \ac{OAM} of opposite sign, as does the measured \ac{CD} of the two bands in the $\sigma_z{\uparrow}$ channel, and in both cases the signal is concentrated around the \ac{SOC} gap.
The absolute sign also agrees once the definitions are matched, because \citet{Kang_NP_21_2024} define the \ac{OAM} as $\operatorname{Im}\langle\partial_{k_x}u_n|\hat{H}-E_n|\partial_{k_y}u_n\rangle$ [their Eq.~(6)], which has the opposite sign of $L_{xy}$ in Eq.~\eqref{eq:L(alpha,beta,n,k) PT}, and their tight-binding \ac{OAM} of the Dirac band in the $\sigma_z\uparrow$ sector is negative.
The spin projection is not exact.
If $\sigma_z$ were conserved, one band of the Kramers pair that forms the Dirac band at $\Gamma$ would carry its full \ac{OAM} of $0.98\hbar$ in the $\sigma_z{\uparrow}$ channel and the other none, whereas the computed spin-up contributions are $0.83\hbar$ and $-0.17\hbar$, a mixing that the two-orbital model of \citet{Kang_NP_21_2024} excludes by construction.

The momentum dependence along $\Gamma\!-\!M$ [Fig.~\ref{fig:CoSn-oam}(c)] distinguishes the first-principles result from the tight-binding model.
The computed \ac{OAM} of the Dirac band falls to half of its maximum at 0.26~\r{A}$^{-1}$, close to the measured \ac{CD} (0.17$-$0.24~\r{A}$^{-1}$), whereas the tight-binding \ac{OAM} reaches half of its maximum only at 0.44~\r{A}$^{-1}$.
The two calculations also differ at $\Gamma$, where the tight-binding \ac{OAM} vanishes, which \citet{Kang_NP_21_2024} attributed to the site-centred inversion symmetry of the kagome lattice, whereas the first-principles \ac{OAM} retains 60\% of its maximum, so the zero at $\Gamma$ is a property of the two-orbital model, which may also reflect that the tight-binding model contains only the itinerant part of the \ac{OAM}, as in the two-band relation of Eq.~\eqref{eq:L-Omega two-band}.
The measured \ac{CD} also stays close to its maximum at $\Gamma$ [Fig.~\ref{fig:CoSn-oam}(c)].

Material-specific computational details: The structure was taken from the experimental data in SpringerMaterials \cite{Villars_SpringerMaterials_sd_0527948}.
The muffin-tin radii $R_\text{MT}$ were 2.00~bohr for Co and Sn.
The valence electron counts were 15 for Co ($3p^{6}3d^{7}4s^{2}$) and 20 for Sn ($4p^{6}4d^{10}5s^{2}5p^{2}$).
A $\Gamma$-centred $11 \times 11 \times 12$ $k$ mesh was used in the \ac{SCF} cycle.

\section{Conclusions}

We have presented \textsc{BerryCPT}, a post-processing code that extends the \textsc{WIEN2k} and \textsc{VASP} packages to the calculation of the band- and $k$-resolved \ac{BC}, \ac{SBC} and \ac{OAM}, as well as the spin-projected \ac{OAM}, directly from the velocity matrix elements of the \ac{DFT} Bloch states.
The Kubo-like perturbation sums contain no derivatives of the wave functions with respect to $\bm{k}$, so the results are gauge invariant and free from the branch ambiguity of Berry-phase methods.
Degenerate perturbation theory provides finite band-resolved values at accidental and symmetry-enforced degeneracies.
Spin-resolved quantities are presently limited to \textsc{WIEN2k}, since \textsc{VASP} does not output spin-diagonal matrix elements.
The \ac{BC}, weighted by the inverse square of the energy separation, converges quickly, whereas the \ac{OAM}, weighted by its inverse, requires many empty states far above the Fermi energy.
\textsc{WIEN2k} offers \acp{HELO}, which improve the description of these high-energy states inside the atomic spheres and make it possible to converge the band sums, an option that has no counterpart in plane-wave \textsc{VASP} calculations.
For the \ce{MoS2} monolayer, the \ac{BC} and \ac{OAM} obtained without \acp{HELO} from \ac{LAPW} and plane-wave calculations on the same structure agree within 1\%.

Wannier interpolation is a popular alternative, in particular when quantities are needed on dense $k$ grids, and 22 maximally localized Wannier functions reproduce the \ac{BC} of \ce{MoS2} at $K$ within about 1\% of the converged reference.
The \ac{OAM} requires special care, since its interpolation needs matrix elements of the Hamiltonian between Bloch states at neighbouring $k$ points in addition to the band energies and overlaps.
When the interface to the \ac{DFT} code computes these matrix elements directly, Wannier functions recover the full \ac{OAM}, including the intra-atomic part that arises from the Mo $d$ orbitals with $m_l=\pm2$ and makes up half of the \ac{OAM} of the valence bands at $K$.
However, the Wannier interfaces of \textsc{WIEN2k} and \textsc{VASP} do not provide the matrix elements needed for the \ac{OAM} calculation.
These matrix elements can be constructed instead from a sum over intermediate bands, but this sum needs states far outside the Wannier window, and extending the sum upward from 22 to 288 bands recovered only half of the intra-atomic part, even though the Wannier bands reproduce the \ac{DFT} bands closely.
\textsc{BerryCPT} avoids these matrix elements altogether and captures the intra-atomic part directly from the output of \textsc{WIEN2k} and \textsc{VASP}.

The materials studied here serve as validation tests and illustrate how the band-resolved quantities can be used.
In centrosymmetric \ce{Bi2Se3}, where the total \ac{BC} vanishes, the \ac{SBC} of both band edges at $\Gamma$ reverses its sign between the topological phase and the trivial phase obtained by reducing the \ac{SOC}, which shows over which part of the \ac{BZ} the bands are inverted.
In noncentrosymmetric \ce{Sb2TeSe2}, the total \ac{BC} of the occupied states is no longer required to vanish, so its $k$-resolved value serves as the marker of the inversion, with a sign change on a small ring around $\Gamma$ that is absent at reduced \ac{SOC}.
These markers locate the band inversion in the \ac{BZ} and complement, rather than replace, the topological invariants obtained from the flow of \acp{HWCC}.

The computed \ac{OAM} reproduces the sign pattern of the \ac{CD}-\ac{ARPES} data for \ce{WSe2} and its reversal between the two chiral enantiomers of \ce{CoSi}, and the spin-projected \ac{OAM} of \ce{CoSn} follows the momentum dependence of the measured spin-resolved \ac{CD} more closely than the two-orbital tight-binding model.
These comparisons remain qualitative, because the \ac{CD} also depends on the final state and on the experimental geometry, but they show that \textsc{BerryCPT} provides the band-resolved \ac{OAM} needed to interpret such measurements without constructing a model Hamiltonian.
The \ac{OAM} also gives the $g$ factors of the bands once the spin contribution is added, and for \ce{WSe2} the values at $K$ agree with magneto-optical measurements in an out-of-plane magnetic field to within about 0.1.
The use of the measured dichroism as a proxy for the \ac{BC} rests on the two-band relation between the \ac{OAM} and the \ac{BC}, which assumes that the parent atomic orbitals carry no orbital moment, so that only the itinerant part of the \ac{OAM} is present.
This assumption does not always hold.
Where the bands are built from orbitals with a finite angular momentum, such as the valence bands of \ce{MoS2} and \ce{WSe2} at $K$, the intra-atomic part of the \ac{OAM} has no counterpart in the \ac{BC}.

\begin{acknowledgments}
The authors thank Ivo Souza, Stepan Tsirkin, and David Vanderbilt for their helpful comments on the preprint of this work.
The authors acknowledge funding provided by the Natural Sciences and Engineering Research Council of Canada under the Discovery Grant Programs RGPIN-2025-054113.
Computing resources were provided by the Digital Research Alliance of Canada.
The authors used Claude (Anthropic) for auditing purposes and cross-checking of data, and take full responsibility for the content of the manuscript.
\end{acknowledgments}

\section*{Supplementary material}

The supplementary material contains the evolution of the \acp{HWCC} for \ce{Bi2Se3} ($Pnma$) and \ce{Sb2TeSe2} ($R3m$) at physical and reduced \ac{SOC}, and the band structure of \ce{Sb2TeSe2} along the high-symmetry lines of the \ac{BZ} with the band-resolved \ac{SBC}.

\section*{Data availability}

The data that support the findings of this article are openly available in the Zenodo repository (DOI: 10.5281/zenodo.24088902).

\bibliography{bibliography}

\input{supplementary}

\end{document}

%% file: supplementary.tex
\clearpage
\acresetall 

\renewcommand\thesection{S\arabic{section}}
\renewcommand\thefigure{S\arabic{figure}}
\renewcommand\thetable{S\arabic{table}}
\renewcommand\theequation{S\arabic{equation}}
\renewcommand\thepage{S\arabic{page}}
\setcounter{section}{0}
\setcounter{figure}{0}
\setcounter{table}{0}
\setcounter{equation}{0}
\setcounter{page}{1}

\begin{center}
    {\large\textbf{Supplementary material}}\\[12pt]
    {\large BerryCPT: A perturbation-theory code for the Berry curvature and orbital angular momentum of Bloch states in first-principles calculations}\\[12pt]
    Andres F. Gomez-Bastidas$^{1}$, Peter Blaha$^{2}$, and Oleg Rubel$^{1}$\\[6pt]
    {\small\itshape
    $^{1}$Department of Materials Science and Engineering, McMaster University, 1280 Main Street West, L8S 4L8, Hamilton, Ontario, Canada\\
    $^{2}$Institute of Materials Chemistry, Vienna University of Technology, Getreidemarkt 9/165-TC, A-1060 Vienna, Austria}
\end{center}

\vspace{12pt}

\begin{figure}[ht]
    \centering
    \includegraphics{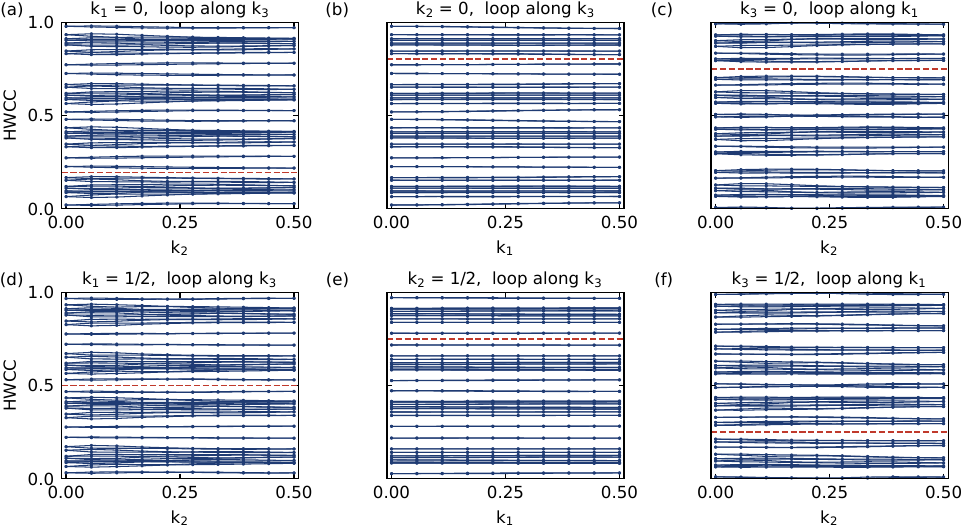}
    \caption{\ce{Bi2Se3} ($Pnma$):
    Evolution of \acp{HWCC} between \ac{TRIM} points in the \ac{BZ} at the physical \ac{SOC}.
    We used 10 points along the Wilson loop and 10 points between \ac{TRIM} points.}
    \label{figSI:Bi2Se3_Pnma-HWCC-full-SOC}
\end{figure}

\begin{figure}[ht]
    \centering
    \includegraphics{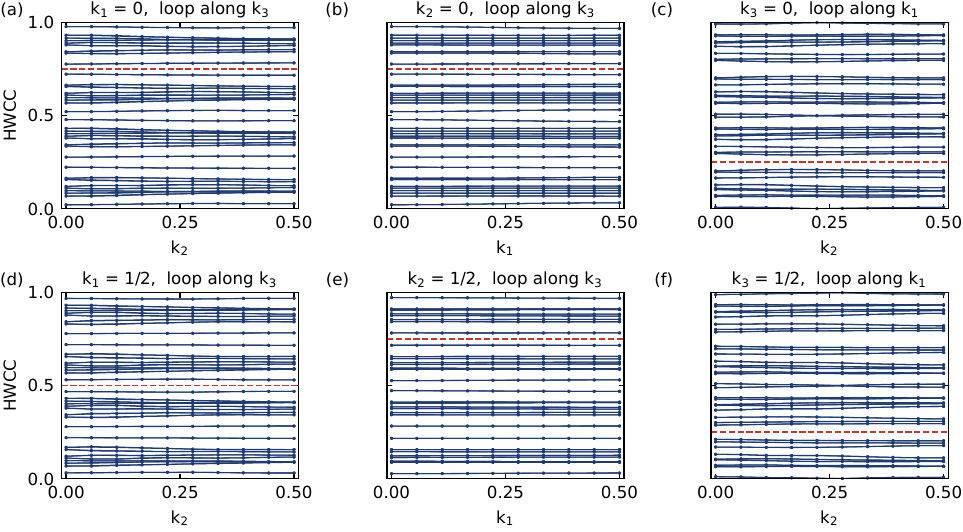}
    \caption{\ce{Bi2Se3} ($Pnma$):
    Evolution of \acp{HWCC} between \ac{TRIM} points in the \ac{BZ} at the reduced \ac{SOC}.
    We used 10 points along the Wilson loop and 10 points between \ac{TRIM} points.}
    \label{figSI:Bi2Se3_Pnma-HWCC-red-SOC}
\end{figure}

\begin{figure}[ht]
    \centering
    \includegraphics{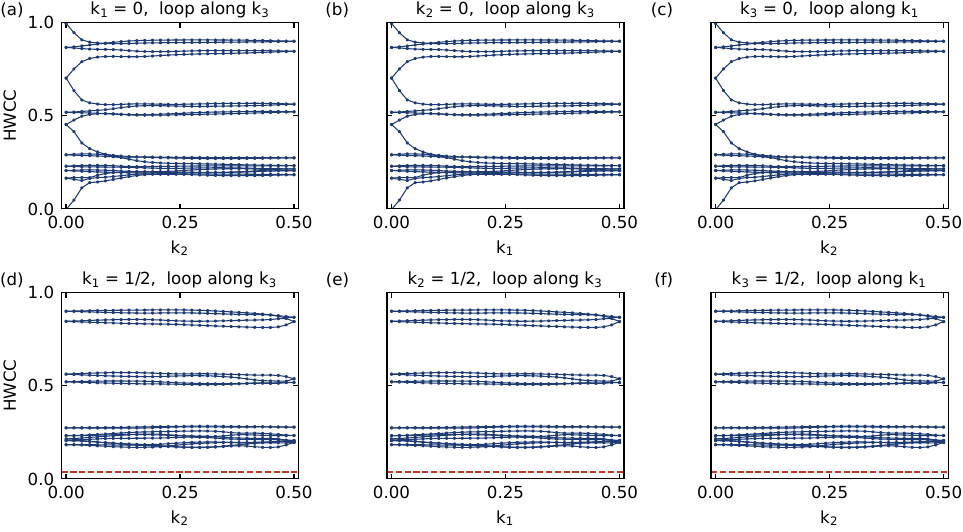}
    \caption{\ce{Sb2TeSe2} ($R3m$):
    Evolution of \acp{HWCC} between \ac{TRIM} points in the \ac{BZ} at the physical \ac{SOC}.
    We used 20 points along the Wilson loop and 30 points between \ac{TRIM} points.}
    \label{figSI:Sb2TeSe2_R3m-HWCC-full-SOC}
\end{figure}

\begin{figure}[ht]
    \centering
    \includegraphics{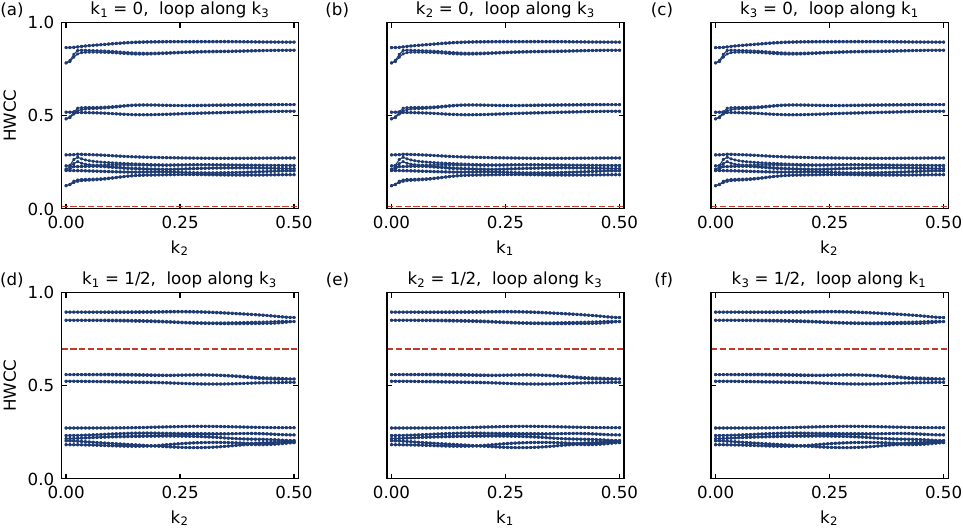}
    \caption{\ce{Sb2TeSe2} ($R3m$):
    Evolution of \acp{HWCC} between \ac{TRIM} points in the \ac{BZ} at the reduced \ac{SOC}.
    We used 60 points along the Wilson loop and 60 points between \ac{TRIM} points.}
    \label{figSI:Sb2TeSe2_R3m-HWCC-red-SOC}
\end{figure}

Figures~\ref{figSI:Bi2Se3_Pnma-HWCC-full-SOC}-\ref{figSI:Sb2TeSe2_R3m-HWCC-red-SOC} show the evolution of the \acfp{HWCC} at the physical and reduced \acf{SOC} in the six planes $k_i=0$ and $k_i=1/2$ ($i=1,2,3$, in units of the reciprocal lattice vectors) that contain the \acf{TRIM} points of the \acf{BZ}.
In each plane, the Wilson loop runs along one reciprocal lattice vector and the \acp{HWCC} are followed along another between \ac{TRIM} points, as indicated above each panel.
A red dashed line marks a reference line that is not crossed by any \ac{HWCC} track, which indicates a gap in the \ac{HWCC} spectrum of that plane.
For \ce{Sb2TeSe2} ($R3m$), the three planes $k_i=0$ are equivalent under the threefold rotation of the $R3m$ point group, and so are the three planes $k_i=1/2$, so panels (a-c) and (d-f) of Figs.~\ref{figSI:Sb2TeSe2_R3m-HWCC-full-SOC} and \ref{figSI:Sb2TeSe2_R3m-HWCC-red-SOC} are identical.

\begin{figure}[ht]
    \centering
    \includegraphics{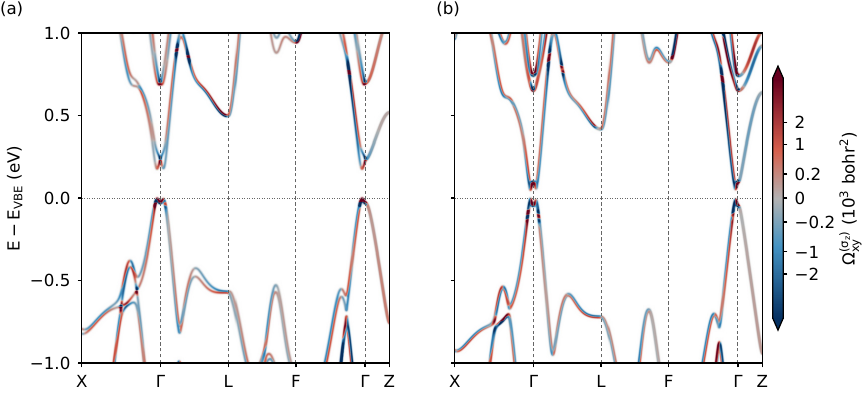}
    \caption{\ce{Sb2TeSe2} ($R3m$): Band structure along the high-symmetry lines of the \ac{BZ} [see Fig.~\ref{fig:Sb2TeSe2_R3m-struct}(b)] overlaid with the band-resolved \acl{SBC} $\Omega^{(\sigma_{z})}_{xy,n}(\bm{k})$ for physical (a) and reduced (b) \ac{SOC} strength.
    The colour scale settings are identical to those in Fig.~\ref{fig:Bi2Se3_R-3m-sbc}, except for the saturation at $\pm5\times10^3$~bohr$^2$.}
    \label{figSI:Sb2TeSe2_R3m-sbc}
\end{figure}